%% file: main.tex
\documentclass[sigconf,screen,balance=false]{acmart}

\usepackage{amsmath}
\usepackage{graphicx}
\usepackage{booktabs}
\usepackage{tabularx}
\usepackage{array}
\usepackage{longtable}
\usepackage{float}
\usepackage{microtype}
\usepackage{enumitem}
\usepackage{needspace}

\newcolumntype{Y}{>{\raggedright\arraybackslash}X}
\newcolumntype{P}[1]{>{\raggedright\arraybackslash}p{#1}}
\copyrightyear{2027}
\acmYear{2027}
\setcopyright{cc}
\setcctype{by}

\acmConference[CHI '27]
{Proceedings of the 2027 CHI Conference on Human Factors in Computing Systems}
{May 10--14, 2027}
{Pittsburgh, PA, USA}

\acmBooktitle{Proceedings of the 2027 CHI Conference on Human Factors in Computing Systems (CHI '27), May 10--14, 2027, Pittsburgh, PA, USA}

\acmDOI{10.1145/3856830.3875887}
\acmISBN{979-8-4007-3071-9/2027/05}

\begin{document}

\title[Exploring Human Participation in Human-Agent Deliberation]{From Observing to Directing: Exploring Human Participation in Human-Agent Deliberation for Opinion Evolution}

\author{Haozhong Liu}
\affiliation{%
  \institution{State Key Lab of CAD\&CG, Zhejiang~University}
  \city{Hangzhou}
  \country{China}
}
\email{haozhong.24@intl.zju.edu.cn}

\author{Xiaoyan Gu}
\affiliation{%
  \institution{State Key Lab of CAD\&CG, Zhejiang~University}
  \city{Hangzhou}
  \country{China}
}
\email{xiaoyangu@zju.edu.cn}

\author{Wenqing Zheng}
\affiliation{%
  \institution{State Key Lab of CAD\&CG, Zhejiang~University}
  \city{Hangzhou}
  \country{China}
}
\email{wenqingzheng@zju.edu.cn}

\author{Yixia Zheng}
\affiliation{%
  \institution{State Key Lab of CAD\&CG, Zhejiang~University}
  \city{Hangzhou}
  \country{China}
}
\email{yixia\_zheng@zju.edu.cn}

\author{Wei Zhang}
\authornote{Corresponding authors.}
\affiliation{%
  \institution{School of Computer and Computing Science, Hangzhou City University}
  \city{Hangzhou}
  \country{China}
}
\email{zw\_yixian@hzcu.edu.cn}

\author{Wei Chen}
\authornotemark[1]
\affiliation{%
  \institution{State Key Lab of CAD\&CG, Zhejiang~University}
  \city{Hangzhou}
  \country{China}
}
\email{chenvis@zju.edu.cn}

\begin{abstract}
Human-Agent Deliberation has emerged as an interaction paradigm for open-ended tasks, where humans and AI agents iteratively exchange perspectives to evolve their opinions. Yet, human participation is often designed around task-specific needs, with limited understanding of how varying participation shapes human opinion evolution. We conceptualize human participation as the allocation of Procedural and Epistemic Influence and, through a theory-informed scoping review, identify four representative participation modes (i.e., Observer, Intervener, Contributor, Director). We operationalized our framework in a within-subject study (N=36). Results show that greater human participation does not uniformly amplify opinion evolution. Contributor showed the greatest expansion of opinion breadth, whereas Intervener and Director showed greater elaboration of persisting claims. Behavioral analysis and interviews further suggest cognitive ownership and attention allocation as possible underlying mechanisms. We discuss implications for dynamically shifting Procedural and Epistemic Influence in future Human-Agent Deliberation systems. 
\end{abstract}



\begin{teaserfigure}
    \centering
    \includegraphics[width=0.92\linewidth]{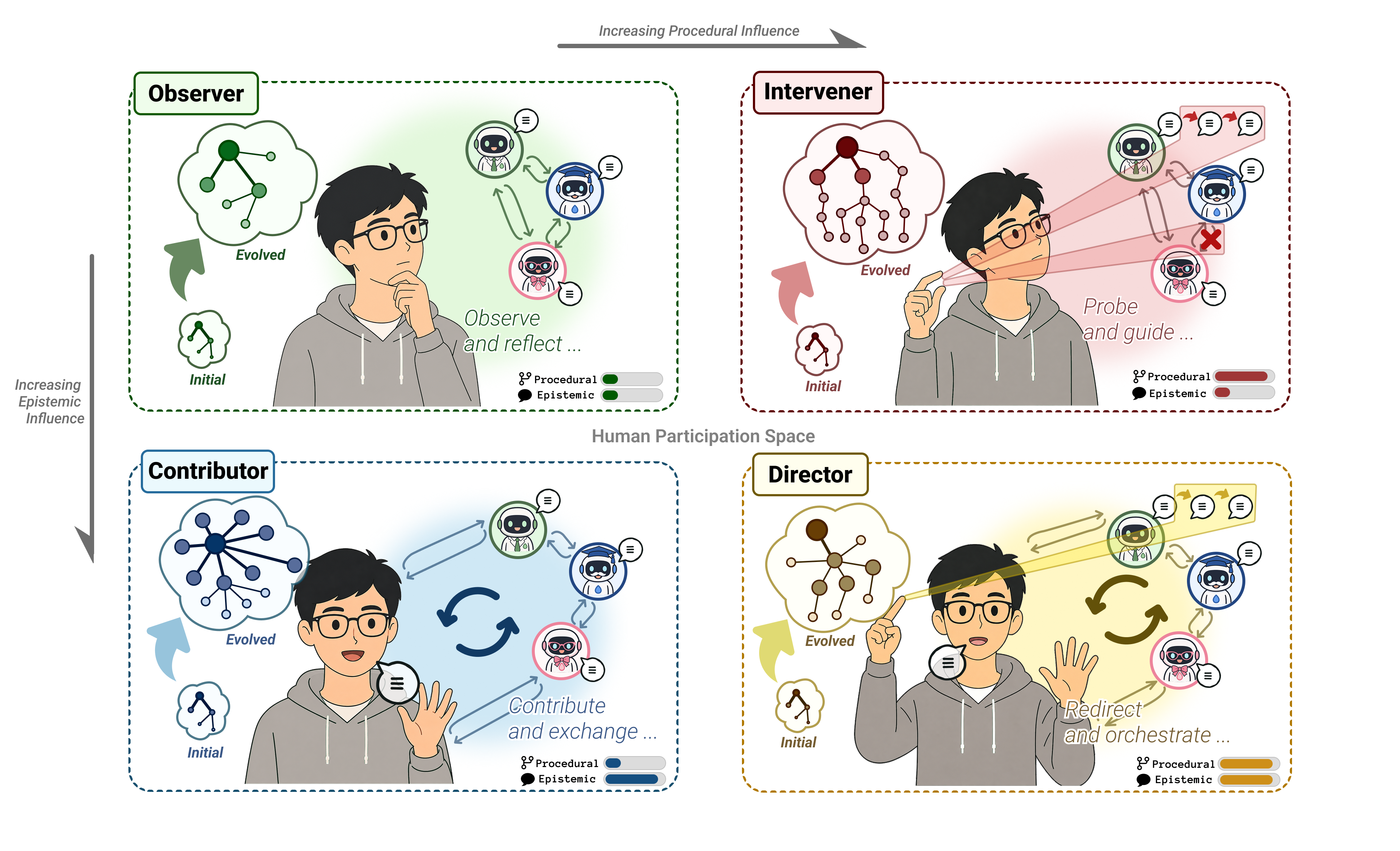}
    \caption{Human participation space in the Human-Agent Deliberation paradigm, organized by Procedural and Epistemic Influence. Procedural Influence concerns how humans steer the deliberation, while Epistemic Influence concerns how they contribute their own views to the exchange. Our theory-informed scoping review identified four representative participation modes reflecting different combinations of the two dimensions: Observer, Intervener, Contributor, and Director.}
    \label{fig:teaser}
    \Description{Human participation space in the Human-Agent Deliberation paradigm, organized by Procedural and Epistemic Influence. Procedural Influence concerns how humans steer the deliberation, while Epistemic Influence concerns how they contribute their own views to the exchange. Our theory-informed scoping review identified four representative participation modes reflecting different combinations of the two dimensions: Observer, Intervener, Contributor, and Director.}
\end{teaserfigure}

\maketitle

\input{sections/01-introduction}
\input{sections/02-related-work}
\input{sections/03-conceptual-framework}

\input{sections/04-system-operationalization}
\input{sections/05-methods}
\input{sections/06-findings}
\input{sections/07-discussion}
\input{sections/08-conclusion}

\begin{acks}
This work was supported in part by the Open Project Program of the State Key Laboratory of CAD\&CG (No.~A2605) Zhejiang University, NSFC (62502423), and approved by the Ethics Committee of the College of Biomedical Engineering and Instrument Science, Zhejiang University. 

We sincerely thank Weitao You, Yifang Wang, and Tianqi Wang for their valuable feedback throughout this research. We also thank all our participants and anonymous reviewers for their time and feedback.
\end{acks}

\bibliographystyle{ACM-Reference-Format}
\bibliography{relatedWork}

\appendix
\section*{Appendix}
\input{sections/appendix}

\end{document}

%% file: sections/01-introduction.tex
\section{Introduction}

Open-ended tasks do not admit a single correct answer \cite{jonassen1997}. Whereas closed questions seek a definitive solution, open-ended tasks invite diverse perspectives to exchange, thus giving rise to deliberation. Deliberation is an iterative process in which multiple perspectives are explicitly articulated, examined, challenged, and reflected upon, enabling individuals to refine their viewpoints \cite{chambers2003}. This process proves effective for open-ended tasks in that it exposes participants to divergent perspectives during discussion \cite{sulik2022, pesonen2022}. According to Piaget’s theory of cognitive development \cite{piaget1985}, such encounters can disrupt existing cognitive structures, prompting individuals to re-examine, reconstruct, and revise their prior thinking---a process we refer to as \textit{opinion evolution}. 

Meanwhile, as AI reasoning capabilities advance, agents are shifting from execution tools toward cognitively independent generators, and increasingly engaging in open-ended tasks. Yet this promise is complicated by an observed tendency toward sycophancy: AI prefers to affirm users' existing views rather than challenging them, weakening the reflective process where humans refine their opinions \cite{10.1145/3772318.3791915, hong-etal-2025-measuring}. Therefore, deliberation offers a natural solution. 

Early work (e.g., Multi-Agent Debate \cite{chateval, optima}) demonstrated that this human process of opinion evolution through cognitive exchange can also be computationally instantiated among AI agents \cite{liang-etal-2024-encouraging}. Building on this insight, studies in HCI have increasingly brought humans and AI agents together in complex open-ended tasks to collaborate cognitively, exchange opinions, and evolve their thinking. We refer to this emerging paradigm as \textit{Human-Agent Deliberation}. 

As more systems benefit from this human-agent exchange, the Human-Agent Deliberation paradigm has been widely adopted across creative design \cite{postermate, duodrama}, decision-making \cite{Ma, 10.1145/3772363.3798870}, brainstorming \cite{10.1145/3613904.3642414, 10.1145/3706598.3714034}, collaborative writing \cite{10.1145/3706598.3714119, 10.1145/3757591, 10.1145/3772318.3790300}, educational dialogue \cite{zhang-etal-2025, 10.1145/3772318.3791657}, etc., where humans interactively share with agents and evolve their opinions. Recent studies have highlighted this cognitive co-creation as a prominent design direction \cite{Ma}. Yet amid this growing trend, human participation in such deliberation remains fragmented across systems and underexplored as a fundamental design variable. Take collaborative writing, for example. Existing systems vary in the degree of human participation, ranging from passively reviewing agent suggestions \cite{10.1145/3706598.3713564, baumler2026} to orchestrating agents to create \cite{10.1145/3742413.3789086, 10.1016/j.eswa.2025.130571}. These designs are shaped by scenario-driven needs and entangled with task-specific variables, making them difficult to generalize into reusable participation guidance. 

Although recent work has begun to move beyond specific scenarios and explicitly explore deliberation itself as an interaction paradigm \cite{mediators, Ma, argsbase}, such efforts remain largely focused on system feasibility and workflow design. However, human participation---through which people directly influence deliberation---has yet to be independently discussed for how it shapes deliberation outcomes, namely opinion evolution. 

Implementations under the Human-Agent Deliberation paradigm continue to flourish \cite{10.1145/3772363.3798499, 10.1145/3706599.3719747, 10.1145/3716553.3750776, 10.1145/3726302.3730092}, but without a higher-level principle to guide human participation from the outset, system designs will remain tied to specific scenarios, with participation configured around task demands and evaluated only afterward. What is still missing is a stable basis for anticipating how different forms of participation shape opinion evolution, so designers can select the most appropriate form for their own contexts. 

To investigate how different forms of human participation shape opinion evolution, in this paper we first decompose the process of Human-Agent Deliberation into a topology of activities in which humans may articulate, examine, and reflect while coordinating or intervening in the unfolding discussion. Human participation, therefore, is conceptualized as human power to influence these different activities. Drawing on Deliberative Democracy \cite{CHUNG_DUGGAN_2020, williams2024deliberative}, we further distinguish this influence along two complementary dimensions: \textit{Procedural Influence} and \textit{Epistemic Influence}. Procedural Influence concerns humans' power to orchestrate, organize, and intervene in the deliberation, whereas Epistemic Influence concerns humans' power to cognitively contribute their perspectives and sustain exchanges with agents through iterative dialogue. From a theory-informed scoping review of existing Human-Agent Deliberation systems, we identified four recurring participation modes: Observer, Intervener, Contributor, and Director, reflecting different combinations of Procedural and Epistemic Influence. We also specified opinion evolution along three measurable dimensions (i.e., position shift, richness change, and quality change) for quantitative evaluation. We then instantiated this conceptual framework into a streamlined, scenario-light research probe, where users can separately experience four participation modes, deliberate with agents, and externalize their opinions. Specifically, we use it to explore the following research questions (RQs): 

\begin{itemize}
    \item \textbf{RQ1:} How do different forms of human participation affect their opinion evolution in Human-Agent Deliberation? 

    \item \textbf{RQ2:} How do humans use different participation features (e.g., free-text contribution, local intervention, speaker selection), and how do these interactions shape the unfolding trajectory of opinion evolution? 

    \item \textbf{RQ3:} How do humans perceive their relationships with agents when participation varies, and what participation do they seek across different situations? 
\end{itemize}

To answer these questions, we conducted a counterbalanced within-subject study with 36 participants, in which each participant completed four deliberation sessions under four participation modes. We quantitatively analyzed the opinion evolution process through the timestamped logs of interaction and opinion updates, with semi-structured interviews to uncover how humans perceived and adapted to different participation modes. Our experimental results revealed that more participation does not uniformly produce more opinion evolution. Contributor showed the greatest expansion of opinion breadth, whereas Intervener and Director exhibited greater elaboration of existing claims. Behavioral analysis and interviews further suggest that cognitive ownership and attention allocation may help explain these patterns. In Director, procedural control made epistemic participation more selective by shaping which perspectives users chose to pursue, but also increasing cognitive burden. Our process-level findings further traced how these effects unfolded over time, revealing how different participation features shaped the trajectory of opinion evolution. Our results suggest that future Human-Agent Deliberation systems should support dynamic ``Goldilocks participation,'' adapting human influence allocation to users’ evolving needs. 

In summary, we make three contributions: 

\begin{itemize}
    \item A conceptual framework that characterizes human participation in Human-Agent Deliberation as the allocation of Procedural and Epistemic Influence, grounded in a theory-informed scoping review that identifies four representative participation modes. 

    \item Empirical evidence of how representative participation modes, reflecting different allocations of Procedural and Epistemic Influence, shape opinion evolution multidimensionally.

    \item A process-level analysis of how participation features shape unfolding opinion evolution trajectories and human-agent relationships, informing dynamic participation design for future Human-Agent Deliberation systems. 
\end{itemize}

%% file: sections/02-related-work.tex
\section{Related Work}

In this section, we first examine how deliberation supports opinion evolution in open-ended tasks through perspective exchange and cognitive friction, and how this mechanism has been extended to human-agent collaboration. We refer to this growing class of systems across diverse domains as Human-Agent Deliberation, where humans and agents iteratively exchange perspectives, while highlighting human participation as a fragmented yet underexplored design variable within this paradigm. 

\subsection{Opinion Evolution Through Open-Ended Task Deliberation}

Open-ended tasks do not admit a single correct answer \cite{jonassen1997}. Whereas closed questions seek a definitive solution, open-ended tasks aim to construct well-reasoned positions, depending on subjective interpretation and judgment \cite{rittel1973, king1994}. Without a ground truth, open-ended tasks give rise to competing perspectives as people draw on different viewpoints, evidence, and interpretive strategies \cite{jonassen2011}. Exposure to disagreement requires participants to explain, reconcile, and respond---this is where deliberation emerges \cite{beauvais2020}. 

Deliberation is defined as an iterative process in which multiple perspectives are explicitly articulated, examined, challenged, and reflected upon, enabling individuals to refine their viewpoints \cite{chambers2003}. Such cognitive friction is especially effective for open-ended tasks, where exposure to others’ ideas can disrupt and reshape their own \cite{sulik2022, pesonen2022}. This mechanism can be explained through Piaget’s Theory of Cognitive Development \cite{piaget1985}: when newly encountered perspectives conflict with existing cognitive structures, individuals experience disequilibrium. To restore equilibrium, they engage in assimilation and accommodation, thereby revising their existing thinking. Applied to deliberation, exposure to diverse views and their subsequent discussion naturally create this process of disruption and reconstruction, through which participants continually examine, temper, and refine their own thinking \cite{butera2019}. We refer to this multidimensional, dynamic process of change as \textit{opinion evolution}. 

In NLP, this mechanism has likewise been applied to multi-agent problem solving \cite{yang2024, zhu2026, tillmann2025}. Recent Multi-Agent Debate (MAD) approaches (e.g., CHATEVAL \cite{chateval}, Optima \cite{optima}) have multiple agents answer the same question, debate to resolve disagreement, and converge on a more accurate answer through voting or consensus \cite{pmlr-v235-du24e, kaesberg-etal-2025-voting, tillmann2025}. Benchmarks have successfully shown that this human process of cognitive refinement through conflict can also be computationally instantiated in AI agents \cite{liang-etal-2024-encouraging}. However, these debates primarily aim to improve agents’ performance on objective problems, such as arithmetic \cite{pmlr-v235-du24e, liang-etal-2024-encouraging} and fact verification \cite{10.1145/3774904.3792285, han-etal-2025-debate}, while human cognition remains outside the discussion. 

With continued advances in complex reasoning and coherent generation \cite{zhu-etal-2025-segment, li-etal-2025-elicit}, AI agents have increasingly moved beyond closed problem solving, as in Multi-Agent Debate, toward generating independent viewpoints \cite{kargupta-etal-2025-tree}. They have already been adopted for open-ended reasoning tasks that traditionally require substantial human time and expertise (e.g., brainstorming \cite{10.1145/3613904.3642414, 10.1145/3706598.3714034},  creative design \cite{postermate, 10.1145/3613904.3642812, 10.1145/3706598.3714057}, collaborative writing \cite{10.1145/3706598.3714119, 10.1145/3757591, 10.1145/3772318.3790300}, etc.). However, once humans enter this deliberative process built on perspective exchange, a growing body of work shows that AI agents fall into sycophancy \cite{10.1145/3772318.3791915, hong-etal-2025-measuring}. That is, rather than prioritizing the strongest reasoning, single LLMs tend to affirm users’ existing views, preferences, and even misconceptions \cite{10.1145/3772318.3791915}. Consequently, the conflict-driven reshaping of human thinking is weakened, leaving users vulnerable to echo chambers \cite{10.1145/3772318.3791915}. Prior work further showed reduced deliberative productivity under sycophantic agreement \cite{ryu-etal-2026-feeling}.  

Therefore, when humans and AI agents engage in substantive cognitive exchange while preserving the reconstructive deliberative process, Human-Agent Deliberation emerges.

\subsection{Human-Agent Deliberation as an Emerging Paradigm}

In increasingly open-ended tasks, Human-agent interaction is shifting from agents as execution tools toward agents as cognitive collaborators \cite{10.1145/3706598.3713527, 10.1145/3706598.3713649}. Early work largely focused on interactions between humans and single agents, where agents typically served either as creation tools (e.g., Wordcraft \cite{wordcraft}, CharacterMeet \cite{charameet}) or as evaluators for human performance (e.g., VoiceCoach \cite{voicecoach}, Impressona \cite{impersona}) \cite{10.1145/3519026, 10.1145/3757594}. As these interactions expanded to more complex open-ended tasks, studies began to demonstrate the benefits of multi-agents working with differentiated roles, compared with a single agent switching repeatedly across cognitive functions \cite{10.1145/3772318.3790375}. At the same time, agents in recent cognitive tasks are also shifting from mechanical executors of predefined tasks to independent collaborators cognitively engaging with humans \cite{10.1145/3772318.3791185, 10.1145/3706598.3713649}. 

For example, PosterMate \cite{postermate} supported poster design through discussion with audience-driven persona agents and a moderator, helping synthesize diverse perspectives into design edits. DuoDrama \cite{duodrama} helps reflective writing by enabling screenwriters to collaborate with role-shifting agents. DAVA \cite{dava} allows users to participate in interdisciplinary discussions with multi-agent role-playing when exploring artworks. In YES AND \cite{yesand}, users brainstorm with tailored agents to build on emerging ideas. Across broader domains including decision consolidation \cite{Ma, 10.1145/3772363.3798870}, ideation \cite{10.1145/3715336.3735789, 10.1145/3772318.3790375}, and sensemaking \cite{10.1145/3742413.3789107, 10.1145/3772318.3791157, 10.1145/3772318.3791560}, these cognitively engaged multi-agent systems facilitate deeper reflection and better outcomes than conventional QA interactions. Despite their different scenarios, these multi-agent systems share a common interaction paradigm, where humans and multiple agents collaboratively engage in an iterative reasoning process by exchanging diverse perspectives in an open-ended cognitive task. In this paper, we refer to this emerging paradigm as \textit{Human-Agent Deliberation}. 

As this trend becomes more evident, recent work has begun to move beyond specific scenarios and explicitly examine deliberation itself as an interaction paradigm \cite{mediators, Ma, argsbase, 10.1145/3772363.3790075, karanam2024towards}. For example, Ma et al. identified Human-Agent Deliberation as a distinct paradigm for decision-making \cite{Ma}; systems like ARGSBASE \cite{argsbase} and Mediators \cite{mediators} also attempted to explicitly instantiate different forms of Human-Agent Deliberation. However, existing studies have only made initial efforts to investigate how the deliberation system should be constructed, such as moderator \cite{argsbase, 10.1145/3706598.3713675} configuration and workflow organization \cite{10.1145/3772318.3791560, Ma, 10.1145/3772363.3798877}. They did successfully validate the feasibility of instantiating deliberation at the artifact level, but provide little principled guidance on power allocation and role arrangement \cite{10.1145/3772318.3791428}. Human-agent roles remain largely system-specific and intuition-driven. 

As instantiations of this emerging paradigm proliferate \cite{10.1145/3765766.3765799, 10.1145/3772318.3791248, 10.1145/3772363.3798906, 10.1145/3706598.3713641, 10.1145/3715275.3732157, 10.1145/3715928.3737479}, more general questions become increasingly pressing: how do different forms of human participation shape the deliberative process and, consequently, the opinion evolution that the deliberation ultimately produces?

\subsection{Human Participation in Human-Agent Deliberation Paradigm}

Existing multi-agent systems with deliberative dialogue exhibit markedly different forms of human participation. Ranging from humans passively absorbing agents’ responses \cite{10.1145/3772363.3798499, 10.1145/3726302.3730092, 10.1145/3691720.3691807} to humans directing the entire deliberation \cite{10.1145/3706599.3719747, 10.1145/3716553.3750776, 10.1145/3772318.3791673}, human participation is typically intertwined with specific task requirements and implementation convenience \cite{10.1145/3742414.3794776, 10.1145/3715070.3749246, 10.1145/3643562.3672611, 10.1145/3706598.3713602}. Few works treat it as an explicit design variable under this deliberation paradigm. Take collaborative writing, for example. Existing systems vary in the degree of human participation, ranging from passively reviewing agent suggestions \cite{10.1145/3706598.3713564, baumler2026} to orchestrating agents to create \cite{10.1145/3742413.3789086, 10.1016/j.eswa.2025.130571}. As a result, participation strategies are often designed around specific functional needs, with limited consideration of how they shape human cognitive processes. 

As human-agent collaboration permeates diverse scenarios, systems under the Human-Agent Deliberation paradigm flourish, thus turning human participation from an implementation choice into a fundamental design question \cite{Ma}. Although prior frameworks describe who takes initiative \cite{10.3115/976909.979651} or how collaborators can adapt \cite{https://doi.org/10.1111/cgf.15107, 10.1145/3519026}, human participation itself must be established as a comparable dimension and evaluated for its cognitive effects; otherwise, deliberation-based human-agent systems will continue to lack cognitively grounded guidelines. 

To address this gap, we systematically examine how different forms of human participation in the Human-Agent Deliberation paradigm shape their opinion evolution (specifically, position shift, richness, and quality), thereby informing the division of roles, ownership allocation, and interaction orchestration in future human-agent cognitive collaboration. 

%% file: sections/03-conceptual-framework.tex
\section{Conceptual Framework}

Existing interactive systems under the Human-Agent Deliberation paradigm exhibit diverse and disparate human participation, while their evaluations of changes in human thinking remain largely scenario-driven \cite{10.1145/3742414.3794776, 10.1145/3772318.3791314, 10.1145/3701188}. To investigate how human participation affects different dimensions of opinion evolution, we therefore first abstract a shared process model for this deliberation paradigm, then conceptualize human participation as the focal design variable and opinion evolution as the corresponding outcome. 

\subsection{Process Model of Human-Agent Deliberation}

To evaluate how human participation influences their opinion evolution throughout deliberation, we first decompose this broader Human-Agent Deliberation paradigm into its fundamental activities and their interaction topology. Drawing on prior deliberation frameworks and recurring structures in Human-Agent Deliberation systems \cite{Ma, argsbase, jonassen1997}, we propose five core activities when humans deliberate with agents: 

\begin{figure*}[t]
    \centering
    \includegraphics[width=0.90\linewidth]{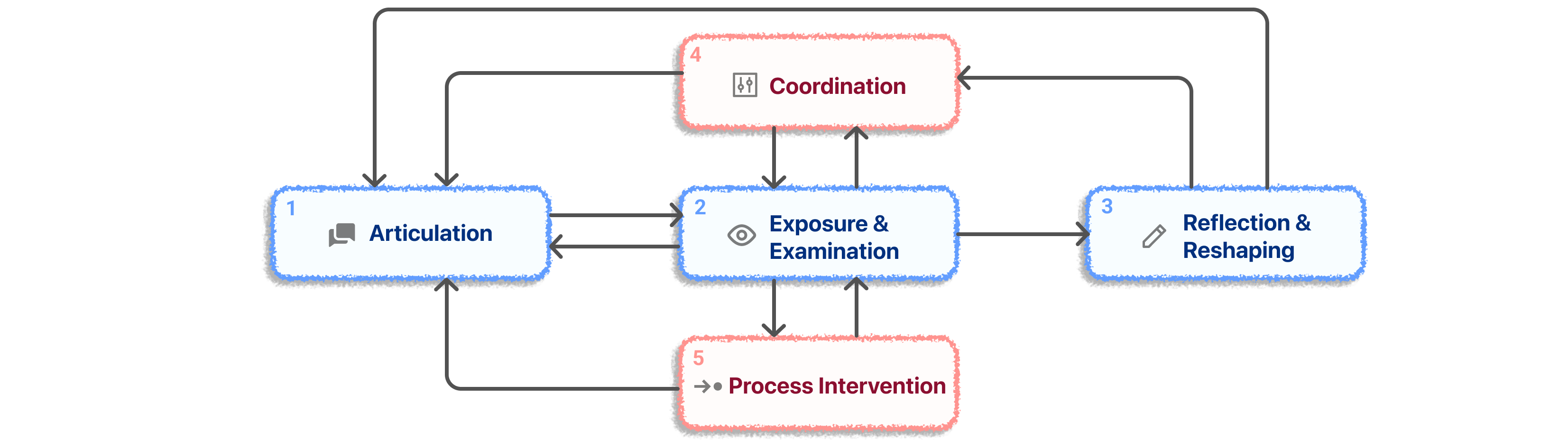}
    \caption{Process model of Human-Agent Deliberation. Articulation, Exposure \& Examination, and Reflection \& Reshaping form the core iterative cycle of perspective exchange and opinion updating. Coordination overall organizes how the deliberation unfolds, while Process Intervention locally redirects or probes emerging points within the ongoing exchange. These activities provide the process-level substrate through which different forms of human participation operate.}
    \label{fig:topo}
    \Description{Process model of Human-Agent Deliberation. Articulation, Exposure \& Examination, and Reflection \& Integration form the core iterative cycle of perspective exchange and opinion updating. Coordination overall organizes how the deliberation unfolds, while Process Intervention locally redirects or probes emerging points within the ongoing exchange. These activities provide the process-level substrate through which different forms of human participation operate.}
\end{figure*}

\begin{itemize}
    \item \textbf{Articulation:} As a sender, a participant articulates to externalize internal thinking into shared deliberative objects, thereby directly entering the deliberation. This may involve positions, evidence, or reasoning in direct exchange with agents. Effective articulation requires sufficient expressive freedom and equal, faithful access to these contributions by other participants.
    
    \item \textbf{Exposure \& Examination:} As a receiver, a participant encounters, inspects, and actively works on the perspectives. This corresponds to the exposure to new angles described in Piaget’s theory of cognitive development, and is a prerequisite for turning the coexistence of perspectives into a genuine deliberation. 
    
    \item \textbf{Reflection \& Reshaping:} It refers to the participant’s self-evaluation of deliberative inputs and the updating of their cognitive structure. According to Piaget, exposure to different perspectives can lead to the reshaping of existing views, including reinforcement, expansion, shifting, or reorganization—through which deliberation derives its value for open-ended tasks.

    \item \textbf{Coordination:} This activity concerns the macro-level organization of human-agent participation and the global direction, including orchestration, navigation, and pacing. Orchestration configures agent order, agent settings, internal structure and interaction counterparts. Navigation governs the overall trajectory and the branching, switching, and redirecting of the ongoing discussion. Pacing manages lifecycle, speaking turns, and discussion duration. 

    \item \textbf{Process Intervention:} For specific needs emerging during an unfolding deliberation, process intervention locally interrupts the ongoing thread. Instead of independently articulating a position, it features requesting, probing, or constraining, adapting the deliberation to contextual needs. 
\end{itemize}

Overall, to form a complete deliberation, humans iteratively articulate while absorbing agents’ perspectives. The resulting interaction fosters reflection on and reshaping of their views. By integrating these changes, humans develop revised positions, which are articulated again. This forms a basic cycle of cognitive exchange and updating in deliberation. Further, triggered by examination or reflection, coordination can reconfigure the macro-level conditions of the process, further driving the articulation and uptake of updated views. When suboptimal exposure gives rise to emergent needs, humans use process intervention to situationally insert derivative cycles of articulation and exposure. Figure~\ref{fig:topo} illustrates this cyclic relationship. 

Through recurrence, nesting, and convergence across rounds of deliberation, these five activities generally compose a dynamic topology, and therefore provide  the process-level substrate through which different forms of human participation operate. 

\subsection{Human Participation Space}

\subsubsection{Conceptualizing Human Participation}

As a collective reasoning process, deliberation between humans and agents may likewise draw on the fundamental theories from democratic deliberation.

Arnstein's Ladder of Citizen Participation (1969) \cite{arnstein1969} defines citizen participation in terms of ``citizen power to influence the end products.'' Inspired by this, we then define the degree of human participation in Human-Agent Deliberation as ``human power to influence the conversation.'' However, such influence power is difficult to capture with a single measure since deliberation comprises multiple intertwined dimensions subject to human intervention. Therefore, to support subsequent evaluation of interaction-level participation, we need to disentangle such influence power into finer-grained dimensions for separate measurement. 

As a foundational framework in deliberation theory, Deliberative Democracy systematically examines deliberation by explaining how collective decisions evolve \cite{CHUNG_DUGGAN_2020, bohman1997}. Centering on the sources of deliberative legitimacy, it characterizes deliberation from two complementary perspectives: procedural legitimacy and epistemic legitimacy \cite{williams2024deliberative}. 

On the one hand, procedural legitimacy holds that the value of deliberation derives from a complete and fair procedure \cite{CHUNG_DUGGAN_2020, habermas1990}. Represented by Jürgen Habermas, this view emphasizes whether the communicative procedure is properly structured and effectively conducted, such as procedural transparency, adherence to deliberative norms, and equal opportunities for voice \cite{cohen1997, benhabib1996}. Rather than converging on an optimal outcome, procedural legitimacy secures fairness by safeguarding the integrity and impartiality of the deliberative procedure itself. 

On the other hand, epistemic legitimacy holds that the value of deliberation lies in discussion itself improving decision quality \cite{estlund1997}. Represented by David Estlund, this view argues that, beyond procedural soundness, deliberation also derives value from the higher quality of collective reasoning it produces \cite{estlund2008}. That is, the legitimacy of deliberation stems from iterative exchange that fully engages each participant epistemically, thus pooling information, correcting biases, and strengthening arguments to ultimately foster more developed viewpoints. Therefore, effective deliberation should also ensure substantive epistemic exchange and mutual engagement among participants \cite{mercier2012, anderson2006}. 

Taken together, humans’ \textit{Procedural Influence} and \textit{Epistemic Influence} in deliberation constitute two critical dimensions of effective deliberation. We do not assume that these dimensions are orthogonal or equally weighted; rather, they provide two theoretically grounded lenses for distinguishing recurring forms of human influence in deliberation. Accordingly, modeling human participation (i.e., human power to influence deliberation) becomes a matter of modeling Procedural Influence and Epistemic Influence within deliberation. 

When AI agents join the discussion, it naturally follows that effective Human-Agent Deliberation should also account for both Procedural and Epistemic Influence. In other words, systems under the Human-Agent Deliberation paradigm should, to some extent, grant humans influence over both aspects. For empirical manipulation, both influence dimensions must first be operationalized at the design level. Considering this, we conducted theory-informed literature coding to identify representative participation modes that interactively map into our conceptual framework.  

\subsubsection{From Participation Framework to Inductive Modes}

\begin{figure*}[t]
    \centering
    \includegraphics[width=0.85\linewidth]{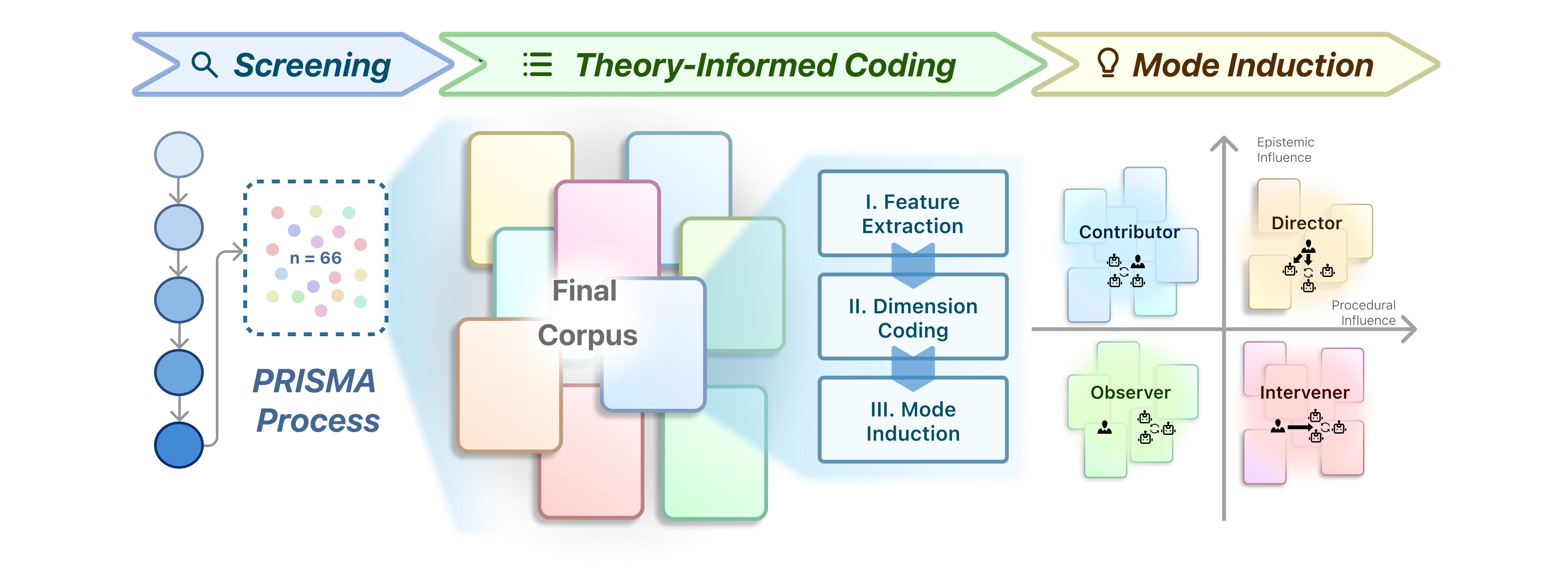}
    \caption{Deriving representative participation modes from a theory-informed scoping review. We first screened existing Human-Agent Deliberation systems through a PRISMA-guided review to establish the final corpus. We then conducted theory-informed coding through feature extraction, dimension coding, and mode induction. This process identified four representative participation modes within the resulting participation space (i.e., Observer, Intervener, Contributor, and Director).}
    \label{fig:workflow}
    \Description{Deriving representative participation modes from a theory-informed scoping review. We first screened existing Human-Agent Deliberation systems through a PRISMA-guided review to establish the final corpus. We then conducted theory-informed coding through feature extraction, dimension coding, and mode induction. This process identified four representative participation modes within the resulting participation space (i.e., Observer, Intervener, Contributor, and Director).}
\end{figure*}

Following prior HCI works that derive design considerations through targeted literature analyses \cite{10.1145/3772318.3791157, 10.1145/3711076, 10.1145/3706598.3713979}, we conducted a theory-informed scoping review \cite{arksey2005scoping} of human-agent systems with deliberative interaction, as summarized in Fig.~\ref{fig:workflow}. Our goal was to (1) ground the proposed procedural-epistemic participation framework in existing human-agent deliberation systems, (2) converge their disparate interactions into representative participation modes guided by our framework, and (3) engineer the participation space to support empirically operable experiments. 

We began with a PRISMA screening process \cite{tricco2018} to establish our corpus. To identify different modes of human participation in Human-Agent Deliberation, we targeted multi-agent systems across diverse scenarios in which humans and AI agents engage in iterative exchanges that jointly contribute to reasoning, discussion, or collaborative exploration. First, we selected ACM Digital Library, IEEE Xplore, and Google Scholar as our initial databases. We searched HCI papers from the past two years using five sets of keywords in titles and abstracts (e.g., \texttt{\detokenize{("human-agent" OR "human-AI" OR "human-LLM") AND ("deliberation" OR "discussion" OR "debate")}}; see Appendix~\ref{app:coding}), yielding 375 records. After removing duplicates and non-archival publications, 292 records remained. We then manually screened titles for domain relevance, retaining 220 records. Abstract screening further excluded literature reviews, studies without iterative deliberative human-agent interaction, and those lacking open-ended tasks, leaving 85 records. Full-text screening next removed empirical studies, papers without a complete system, and agents as tools, reducing the pool to 61 records. Finally, we snowballed 5 relevant studies known to us, bringing our final corpus to 66 papers that instantiate this Human-Agent Deliberation paradigm. 

To conceptualize their dispersed, scenario-specific interaction affordances as explainable participation modes, we conducted a manual three-stage inductive coding \cite{fereday2006} guided by our procedural–epistemic framework:

\textbf{I. Feature Extraction.} For each system, we objectively extracted the interactive actions available to humans when engaging with agents (e.g., ``User can ask agents questions under guidance.'' or ``User manually selects agent persona according to current task.''), focusing on how humans could influence or control the deliberation within each specific scenario. 

\textbf{II. Dimension Coding.} Following our earlier decomposition of human participation (i.e., the power to influence the deliberation), we binarily coded the extracted interaction features as ``high'' or ``low'' along both Procedural and Epistemic Influence. Instead of indicating that participation is inherently discrete, this coding provides a concise and comparable representation of the broader Human-Agent Deliberation design space, while also supporting the experimental abstraction of participation configurations. 

\begin{itemize}
    \item \textbf{Procedural Influence} was coded as high when humans could actively organize the orchestration among agents, such as selecting, judging, redirecting, ordering, branching, etc.; it was coded as low otherwise. 

    \item \textbf{Epistemic Influence} was coded as high when humans could freely contribute their own views and sustain  exchanges with AI agents in an iterative discussion; it was coded as low otherwise. 
\end{itemize}
    
\textbf{III. Mode Induction.} Combining high and low levels of Procedural and Epistemic Influence, the 66 systems fell into four configurations: Proc. Low, Epis. Low ($n=13$); Proc. High, Epis. Low ($n=12$); Proc. Low, Epis. High ($n=25$); and Proc. High, Epis. High ($n=16$).
    
Their recurrence supports treating Procedural and Epistemic Influence as two distinguishable design dimensions rather than one single participation axis. As all four configurations repeatedly appeared across scenarios, we further induced them into four representative participation modes---Observer, Intervener, Contributor, and Director---to provide a comparable and operable conceptual language for this paradigm. 

\begin{itemize}
    \item \textbf{Observer (Lower Proc., Lower Epis.):} Humans, remaining outside the deliberation, observe and interpret agents’ discussion while reflecting on their perspectives. However, their own views do not explicitly enter the mutual and iterative exchange with the agents, nor can they orchestrate how it unfolds. 

    \item \textbf{Intervener (Higher Proc., Lower Epis.):} Humans shape how the discussion proceeds through procedural intervention, such as requesting, orchestrating, or directing focused exchanges among agents. In contrast, they do not contribute their own views as a sustained participant in iterative dialogue. 

    \item \textbf{Contributor (Lower Proc., Higher Epis.):} Humans participate as epistemically comparable interlocutors alongside the agents. Their cognitive exchange with agents allows their own views to fully shape the discussion, but they lack elevated authority over agent configuration or deliberation orchestration. 

    \item \textbf{Director (Higher Proc., Higher Epis.):} Humans lead the deliberation as its primary controller. They can not only direct the discussion trajectory and control the interaction logic, ordering, and configuration among agents, but fully contribute their own views through sustained exchange as well.  
\end{itemize}

As representative forms of human participation, these four modes will support subsequent system operationalization and our evaluation of opinion evolution throughout Human-Agent Deliberation. Coding results are provided in supplementary materials.

\subsection{Opinion Evolution}

As we have defined, opinion evolution refers to the dynamic changes in human viewpoints throughout deliberation. It constitutes a core outcome of deliberation which we seek to explore. Unlike a polarized final decision, an opinion is a multidimensional cognitive structure comprising stance, claims, and supporting reasoning. Therefore, even when the core stance does not reverse, evolution may still occur through shifts in perspective, reweighting of reasons, or expansion of content. For a finer-grained evaluation, we conducted a data-grounded concept elicitation to decompose opinion evolution. 

First, we selected DebateGPT \cite{salvi2025}, an open-source controlled debate dataset developed to study conversational persuasiveness, as our opinion corpus. It contains debate records from 750 participants across 30 topics, including their opening arguments, rebuttals, and closing statements, which reflects how deliberative exchange shapes human thinking. From this dataset, we sampled 60 pairs of statements, each consisting of a participant’s opening argument (\texttt{argument}) and closing statement (\texttt{conclusion}) from the same debate. We required over 60 words in each statement (317 pairs) and randomly selected two eligible pairs per topic, yielding 60 pairs across all 30 topics. The supplementary materials list the \texttt{debateID} and metadata. Next, for each statement pair, two researchers independently extracted specific change units in expressed stance, claims, and considerations (e.g., ``introducing a new stakeholder'' or ``adding an example''). This process followed predefined criteria, with an overlapping subset used for consistency checking. Across the corpus, 97 units of opinion change were extracted. We then grouped these changes and iteratively refined their boundaries through repeated comparison. 

Ultimately, we identified three dimensions of opinion evolution that humans may undergo during deliberation: 

\begin{itemize}
    \item \textbf{Position Shift:} The overall directional change between the initial and final stance.

    \item \textbf{Richness Change:} Changes in the amount and scope of content elaborated in an opinion. It includes both within- and between-opinion richness. Within-opinion richness describes the extent to which an individual claim is elaborated through reasons, evidence, conditions, or explanations, reflecting how sufficiently a single claim is developed. Between-opinion richness emphasizes the expansion of perspective diversity. It captures the breadth of considerations covered in an opinion. 

    \item \textbf{Quality Change:} Changes in the overall extent to which an opinion is convincingly, logically, and coherently justified. It includes changes in clarity, logical coherence, justificatory strength, and trade-off consideration. 
\end{itemize}

This decomposition allows us to examine whether different participation modes affect distinct aspects of opinion evolution---and where the deliberation ultimately leads---rather than reducing their effects to a single measure of overall opinion shift.

%% file: sections/04-system-operationalization.tex
\section{System Operationalization}

\subsection{Deliberation Process Design}

\begin{figure*}[t]
    \centering
    \includegraphics[width=\linewidth]{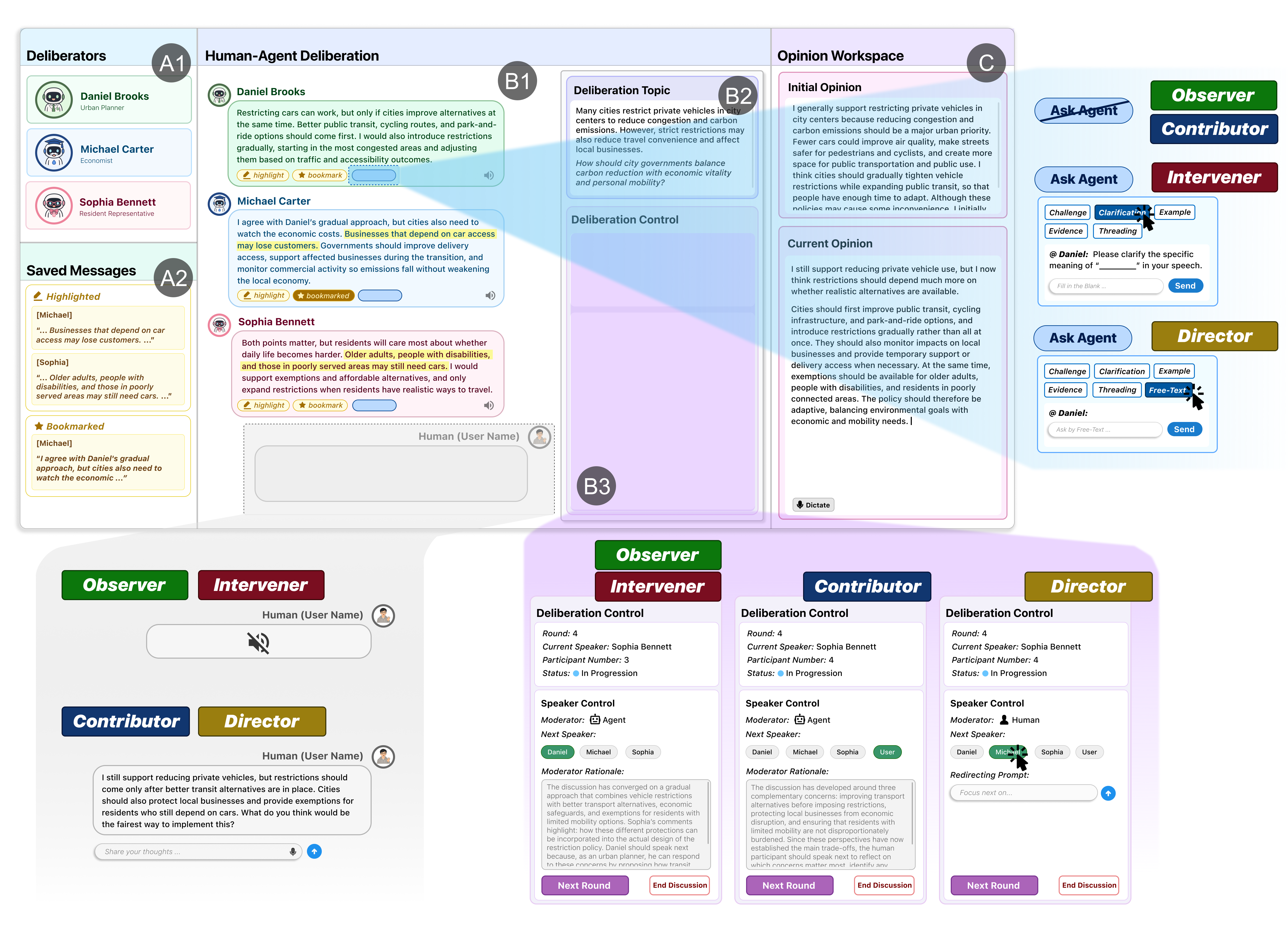}
    \caption{Research probe and participation-mode configurations. The interface includes agent deliberators (A1), saved messages (A2), the main deliberation conversation (B1), topic information (B2), deliberation controls (B3), and the Opinion Workspace (C), where participants are guided to continuously externalize their evolving views. Observer supports only viewing and saving messages; Intervener adds an Ask Agent button to intervene in procedure; Contributor enables free-text contributions when selected by the moderator; Director combines these capabilities with control over deliberation direction and speaker selection responsibility.}
    \label{fig:system}
    \Description{Research probe and participation-mode configurations. The interface includes agent deliberators (A1), saved messages (A2), the main deliberation conversation (B1), topic information (B2), deliberation controls (B3), and the Opinion Workspace (C), where participants are guided to continuously externalize their evolving views. Observer supports only viewing and saving messages; Intervener adds Ask Agent button to intervene in procedure; Contributor enables free-text contributions when selected by the moderator; Director combines these capabilities with control over deliberation direction and speaker selection responsibility.}
\end{figure*}

We operationalized the process model in Sec.~3.1 as a shared deliberation workflow to remain grounded in established deliberative practices while allowing only human participation affordances to comparably change. We deliberately kept the interface and function design streamlined and scenario-light, retaining only mechanisms directly involved in perspective exchange and reflective dialogue, so that the effects of different participation on opinion evolution could be isolated with fewer task-specific confounds. 

Overall, our research probe allows a human and multiple AI agents to deliberate iteratively on the same open-ended question through a conversational interface, as illustrated in Fig.~\ref{fig:system}. It guides users to first express their initial opinions independently, engaging with persona-based agents under different participation modes while continuously externalizing and updating their evolving thoughts as records.

Within the deliberation session, the probe instantiated the five activities in our process model (Fig.~\ref{fig:topo}) as follows: 

\begin{itemize}
    \item \textbf{Articulation:} To equally support explicit contribution, all participants can articulate their positions through natural language when permitted. These utterances are presented chronologically as message bubbles in the Area (B1) of Fig.~\ref{fig:system}. 

    \item \textbf{Exposure \& Examination:} Deliberation should keep participants continuously and sufficiently exposed to all perspectives entering the deliberation. Hence, our probe maintains all utterances, branches, and response relations visible to all participants throughout the discussion, regardless of participation mode. 

    \item \textbf{Reflection \& Reshaping:} Unlike public articulation, our system probe should also encourage participants to reflect on the discussion and remain open to changes in their views. To capture their thoughts as faithfully and in real time as possible, the system continuously prompts human participants to externalize their current opinions in Area (C). 

    \item \textbf{Coordination:} Coordination translates the overall organization of the discussion into actionable controls. It includes participant selection and speaking order as orchestration; conversation redirection, branch setting, and speaker prompting as navigation; and round progression as pacing. Empowered participants coordinate through Area (B3). 

    \item \textbf{Process Intervention:} Distinct from overall planning or restructuring, process intervention acts on local needs emerging in the ongoing discussion. To prevent introducing intervener's own epistemic content into the deliberation, our instantiation allows participants to interrupt after another utterance and request a response from that speaker through only keyword-based fill-in prompts rather than free-form language. A threading function also allows two participants to be selected for a one-on-one dialogue. 
\end{itemize}

Following prior work \cite{chateval, argsbase}, each deliberation involved 3 or 4 participants (3 agents, or 3 agents plus 1 human), together with one moderator (agent or human), depending on the participation mode. All agents used GPT-5 \cite{gpt5} (deliberators$^{\text{temp}=0.6}$ and moderator$^{\text{temp}=0.2}$). Each agent deliberator was assigned a human-like name and professional role. They shared the same behavioral policy, but each had a manually crafted persona and a corresponding knowledge resource. They also received the topic information and the discussion history in the same context. As deliberators, utterances from humans and agents enter the shared conversation in the same manner. When permitted, the agent moderator summarizes the ongoing discussion and selects the next speaker considering the current context while maintaining balanced participation. The timestamped logs record all interaction behaviors and the revision timeline of externalized opinions. Appendix~\ref{app:system} summarizes the agent configurations, with prompt templates provided in our supplementary materials.

\subsection{Participation Mode Configuration}

\begin{table*}[t]
\centering
\small
\setlength{\tabcolsep}{5pt}
\renewcommand{\arraystretch}{1.15}
\caption{Operationalization of the Four Representative Participation Modes}
\label{tab:participation_modes}
\begin{tabularx}{\linewidth}{@{}l c c Y@{}}
\toprule
\textbf{Participation Mode} &
\textbf{Procedural Influence} &
\textbf{Epistemic Influence} &
\textbf{Specific Design} \\
\midrule

\textbf{Observer} &
Lower &
Lower &
Humans observe from outside to absorb agent discussions. They can only perform basic actions such as highlighting or bookmarking agent utterances, cannot contribute as a speaker or intervene in the discussion, and cannot select the next speaker. \\

\addlinespace

\textbf{Intervener} &
Higher &
Lower &
Building on Observer, an Ask Agent button intervenes in procedure. Users can interrupt an agent deliberator and request challenge, clarification, example, or evidence through keyword-based fill-in prompts rather than free-form language. A Threading control also allows users to initiate a one-on-one exchange between two agents. Thus, users intervene in the process but do not participate as speakers, contribute their views through sustained dialogue, or select the next speaker. \\

\addlinespace

\textbf{Contributor} &
Lower &
Higher &
Building on Observer, humans participate as peer deliberators alongside three agents. They can freely articulate their views in natural language only when selected by the moderator, but cannot decide when to speak or exercise coordination or process-intervention controls. \\

\addlinespace

\textbf{Director} &
Higher &
Higher &
As both the epistemic and procedural lead, Director inherits all capabilities of the other modes. In addition, users can freely redirect the discussion or address agents through \text{@}-mentions, while also taking overall coordination responsibility by selecting participants, controlling pacing, and assigning the next speaker through Area (B3). \\

\bottomrule
\end{tabularx}
\Description{This table compares the four representative participation modes—Observer, Intervener, Contributor, and Director—along two dimensions: Procedural Influence and Epistemic Influence. Observer has low influence on both dimensions and mainly observes agent discussions. Intervener has high procedural but low epistemic influence, allowing users to intervene through structured prompts and threading without directly contributing as a speaker. Contributor has low procedural but high epistemic influence, allowing users to participate as peer deliberators through free-form contributions while lacking control over discussion flow. Director has high influence on both dimensions, combining direct contribution with control over speaker selection, pacing, redirection, and other coordination functions.}
\end{table*}

Within the unified interface described above, the four participation modes were operationally abstracted from the interaction features extracted in our coding, and each differed in their levels of Procedural and Epistemic Influence. Under the shared activity topology introduced in Sec.~3.1, each mode differs in how agency is allocated across particular deliberative activities and which interaction pathways are available. Table~\ref{tab:participation_modes} summarizes how these affordances are configured across the four modes, where the higher and lower labels describe the relative positions of these configurations in the participation space.

\subsection{Pilot Refinement} 

To calibrate our participation manipulation, we conducted a pilot study with 5 participants (2 HCI researchers and 3 non-HCI users with varying LLM experience), none of whom participated in the main study. Participants completed the full four-mode protocol and verbalized any ambiguities and unmet needs. Accordingly, we refined our probe by: 

\begin{itemize}
    \item \textbf{Opinion externalization.} We strengthened both visual cues and verbal instructions for the Opinion Workspace, further emphasizing continuous externalization of current thoughts as a coherent opinion. We added an explicit round-end reminder when no edits occurred to preserve the temporal alignment between workspace and current thinking. 

    \item \textbf{Interaction accessibility.} We introduced text-to-speech for every agent utterance and speech input for human contribution to support sustained exposure and reduce efforts. 

    \item \textbf{Deliberation content.} We specified several agent personas and shortened agent utterances to improve clarity. 
\end{itemize}

%% file: sections/05-methods.tex
\section{Methods}

To compare the effects of different participation modes, we conducted a counterbalanced within-subject study with 36 participants, in which each participant completed four deliberation sessions under the four participation modes, each paired with a different but comparable open-ended topic according to a Latin-Square assignment \cite{bradley1958}. 

\subsection{Task Selection}

To isolate the effects of participation, the four open-ended topics needed to be comparable in their suitability for deliberation (e.g., difficulty, domain expertise, etc.). Meanwhile, topics across domains helped support cross-scenario generalizability and prevented any single domain from disproportionately dominating our study. Therefore, we conducted a task-selection pre-study to identify four domain-diverse yet deliberatively comparable questions. 

Drawing on the frequent scenarios in the human-agent deliberative paradigm identified by our literature coding, we first constructed 10 candidate open-ended questions and recruited 10 participants with varied disciplinary backgrounds. Participants then rated each question using six 7-point Likert items assessing open-endedness, refinement potential, expertise requirement, perspective diversity, complexity, and opinion rigidity. We calculated the mean and standard deviation (SD) for each criterion. Based on our predefined criterion-specific thresholds (specifically, a moderate level preferred for expertise requirement), we classified each criterion as satisfied, partially satisfied, or not satisfied, and assigned a numerical score to each classification. The aggregated score across six criteria then provided an overall suitability. 

We therefore selected the four most suitable questions based on their rankings, prioritizing domain diversity and comparable complexity when ties occurred (see Table~\ref{tab:task_selection}). The resulting questions covered employee promotion (T4), urban policy (T5), data governance (T6), and curriculum reform (T10). Appendix~\ref{app:task} includes more screening details. 

\begin{table*}[t]
\centering
\caption{Ratings of the Selected Open-Ended Tasks}
\label{tab:task_selection}
\small
\setlength{\tabcolsep}{4pt}
\renewcommand{\arraystretch}{1.15}
\begin{tabular*}{\linewidth}{@{\extracolsep{\fill}}llcccccc@{}}
\toprule
\textbf{Task} &
\textbf{Topic} &
\shortstack{\textbf{Open-}\\\textbf{endedness}} &
\shortstack{\textbf{Refinement}\\\textbf{Potential}} &
\shortstack{\textbf{Expertise}\\\textbf{Requirement}} &
\shortstack{\textbf{Perspective}\\\textbf{Diversity}} &
\shortstack{\textbf{Task}\\\textbf{Complexity}} &
\shortstack{\textbf{Opinion}\\\textbf{Rigidity}} \\
\midrule
T4  & Employee Promotion & $6.0 \pm 0.82$ & $5.9 \pm 0.74$ & $3.3 \pm 1.16$ & $6.3 \pm 0.82$ & $5.9 \pm 0.74$ & $2.5 \pm 0.71$ \\
T5  & Urban Mobility & $6.5 \pm 0.53$ & $6.1 \pm 0.74$ & $3.9 \pm 0.99$ & $6.6 \pm 0.52$ & $5.7 \pm 0.95$ & $2.8 \pm 0.63$ \\
T6  & Data Governance & $6.3 \pm 0.48$ & $5.9 \pm 0.57$ & $4.1 \pm 0.74$ & $6.6 \pm 0.52$ & $5.7 \pm 0.48$ & $2.9 \pm 0.74$ \\
T10 & Curriculum Reform & $6.3 \pm 0.48$ & $6.0 \pm 0.67$ & $4.0 \pm 0.94$ & $6.1 \pm 0.88$ & $5.7 \pm 0.95$ & $3.0 \pm 1.05$ \\
\bottomrule
\end{tabular*}
\Description{This table summarizes ratings for the four selected open-ended tasks—Employee Promotion, Urban Mobility, Data Governance, and Curriculum Reform—across six criteria: open-endedness, refinement potential, expertise requirement, perspective diversity, task complexity, and opinion rigidity. All four tasks received similarly high ratings for open-endedness, refinement potential, and perspective diversity, moderate ratings for expertise requirement and task complexity, and relatively low ratings for opinion rigidity, indicating broadly comparable suitability for deliberation.}
\end{table*}

\subsection{Procedure}

Our study was conducted in person in a university discussion room; all sessions were screen- and audio-recorded using OBS Studio \cite{obsstudio}. Before the experiment, participants provided informed consent and completed a pre-study questionnaire reporting demographics, prior AI experience, and familiarity with the four topic domains to gauge individual differences. The experimenter then provided a standardized walkthrough of the study procedure and interface, followed by brief hands-on practice with the four participation modes. Inspired by our pilot, we specifically emphasized that participants should allow their opinions to flow naturally without deliberately preserving or changing them, and instructed them to continuously update the Opinion Workspace with a coherent paragraph faithfully reflecting their current thoughts. 

Participants then completed four deliberation sessions, one under each participation mode. We viewed Observer as the reference condition because of its minimal-participation configuration, against which the additional influence could be compared. The mode order and mode–topic pairings were both Latin-Square counterbalanced to reduce order effects and topic-specific confounds. Before each deliberation, participants first wrote down the initial opinion on the assigned topic and reported a 7-point subjective certainty. Next, participants engaged through their granted permissions and kept the Opinion Workspace aligned with their current thinking throughout. Participants ended the deliberation when feeling that either the discussion or their own thinking yielded little progress. No constraints were imposed on the number of rounds, session duration, or reaching consensus. At the end, they submitted this final opinion and again rated their subjective certainty. Following every deliberation, a nine-item 7-point Likert questionnaire assessed the adapted NASA-TLX cognitive load \cite{hart1988}, manipulation checks, and perceived opinion change; a brief interview then probed their mental models and decision-making rationales. After completing all four sessions, participants joined a 30-minute semi-structured interview comparing how different modes reshaped their thinking and perceived role. 

\subsection{Participants}

An a priori power analysis for a four-condition repeated-measures design using G*Power \cite{faul2007} (effect size $f = .20$, significance level $\alpha = .05$, power $1-\beta = .80$, correlation among repeated measures = $.50$) indicated a required sample size of 36 participants. Participants were recruited through the university's internal forum and social media. From 79 eligible applicants, we selected 36 participants (18 males and 18 females, $M_{\text{age}} = 28.31$, $SD = 5.63$, detailed demographics are provided in Appendix~\ref{app:demog}) considering diversity in age, education, discipline, and prior experience with AI. The experiment lasted around 130 minutes; participants received approximately \$20 (140 RMB) in compensation. This study was approved by the institute's ethical review board. 

\subsection{Measures}
\subsubsection{Opinion Evolution}

To decompose the entangled opinion changes into comparable atomic units, we first segmented all initial and final opinions into sub-opinions, each defined as a semantic unit centered on a distinct claim, judgment, or consideration. 

We denote the resulting sets of sub-opinions from the initial and final opinions as 
$I = \{i_1, \ldots, i_m\}$ and
$F = \{f_1, \ldots, f_n\}$,
where $i_j$ and $f_k$ denote the $j$-th initial and $k$-th final sub-opinions, respectively.

We used GPT-5.5 \cite{gpt55} to semantically segment each opinion into independently interpretable sub-opinions with their supporting reasons or evidence together retained (987 in total, averaging 3.43 per opinion). Among the 288 opinion texts, we randomly sampled 50 ($17.4\%$) for independent re-segmentation by two researchers. Inter-rater agreement on segmentation boundaries was substantial ($\kappa = .77$) \cite{cohen1960}. Disagreements were reconciled through discussion, against which the GPT-generated segmentations achieved a boundary-level F1 score of $.83$. In the same random sample set, boundary-level F1 was $.83$ (Observer, $n=12$), $.81$ (Intervener, $n=13$), $.81$ (Contributor, $n=13$), and $.87$ (Director, $n=12$). All manual coding in this section was blinded to each session’s participation mode. 

\begin{figure*}[t]
    \centering
    \includegraphics[width=\linewidth]{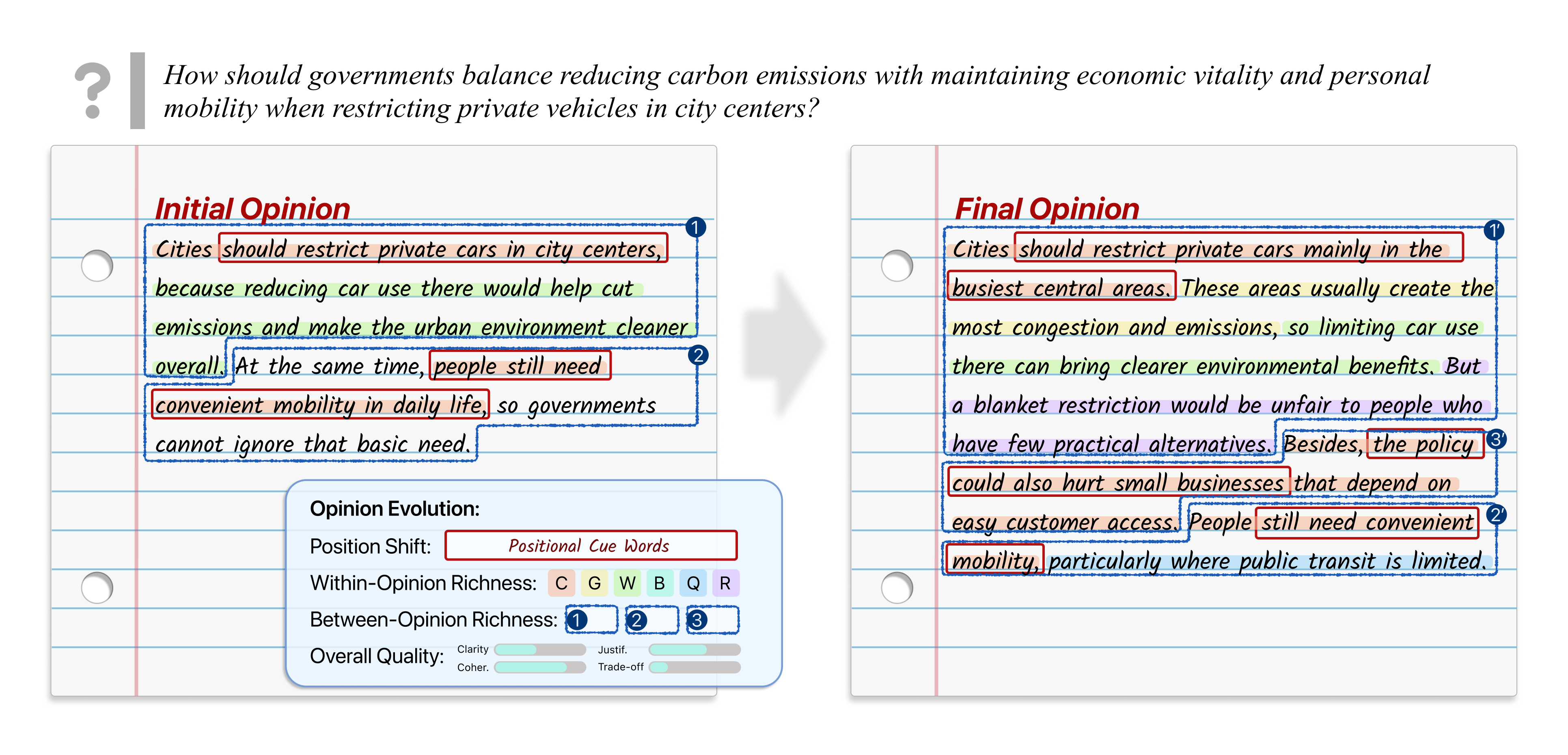}
    \caption{Illustration of the opinion-evolution measures. Initial and final opinions are compared along dimensions: Position Shift, Within-Opinion Richness, Between-Opinion Richness, and overall Opinion Quality, following our conceptual framework in Sec.~3.3}
    \label{fig:opEvo}
    \Description{Illustration of the opinion-evolution measures. Initial and final opinions are compared along four dimensions: Position Shift, Within-Opinion Richness, Between-Opinion Richness, and overall Opinion Quality, following our conceptual framework in Sec.~3.3}
\end{figure*}

\begin{itemize}
    \item \textbf{Position Shift.}
    Two researchers independently coded the overall position change between each opinion pair $(I, F)$ on a four-level ordinal scale via a discussed rubric (briefly, 0: unchanged, 1: minor strengthening or weakening, 2: substantial strengthening or weakening, 3: reversal). Inter-rater agreement was 88\%, with weighted Cohen's $\kappa = .84$; disagreements were resolved through consensus.
    
    \item \textbf{Richness Change.}
    \begin{itemize}
        \item \textbf{Within-Opinion Richness Change.}
        It describes the extent to which individual sub-opinions are internally elaborated. The Toulmin Argument Pattern (TAP) \cite{toulmin1958}, a widely accepted framework for characterizing argument structure, decomposes an argument into six components: Claim, Grounds, Warrant, Backing, Qualifier, and Rebuttal (Fig.~\ref{fig:opEvo}). In our study, we operationalized elaboration as the number of TAP components present. Let $E = \{C, G, W, B, Q, R\}$. For each sub-opinion $s$,
        \[
        T(s) = \sum_{e \in E} \mathbb{I}[e \text{ is present in } s] \in [0,6].
        \]
        We then define
        \[
        R_w(I) = \frac{1}{m}\sum_{j=1}^{m} T(i_j),
        \qquad
        R_w(F) = \frac{1}{n}\sum_{k=1}^{n} T(f_k).
        \]
        The within-opinion richness change is therefore $\Delta R_w = R_w(F) - R_w(I)$. We used a fixed rubric with GPT-5.5 to independently identify the presence of the six TAP components. A manual validation on a random $15\%$ sample yielded a macro-F1 score of $.89$.

        This measure averages over all sub-opinions at each stage, so adding or dropping claims can change the average. To further examine how persisting claims developed, we used GPT-5.5 to propose matches between initial and final sub-opinions. Two researchers independently checked and refined the matches using the full texts. To capture the elaboration of retained sub-opinions, we manually scored the same matched claims using five-point human elaboration ratings and TAP component counts, then averaged the paired changes within each session for each assessment (see Appendix~\ref{app:match} for details).
    
        \item \textbf{Between-Opinion Richness Change.}
        For perspective diversity, we used the number of segmented sub-opinions described above, with $\Delta R_b = |F| - |I|$.
    \end{itemize}

    \item \textbf{Quality Change.}
    As defined in Sec.~3.3, we assessed overall quality change through clarity, logical coherence, justificatory strength, and trade-off consideration. Two researchers independently rated each dimension using a discussed 7-point rubric. Inter-rater reliability was assessed using weighted Cohen's $\kappa$ ($\kappa_{\text{clarity}}=.82$, $\kappa_{\text{coherence}}=.66$, $\kappa_{\text{justification}}=.72$, and $\kappa_{\text{trade-off}}=.76$). The mean of four dimension scores defined the overall quality, and quality change was computed as $\Delta Q = Q_f - Q_i$. 
\end{itemize}

\subsubsection{Subjective Measures}

\begin{itemize}
    \item \textbf{Cognitive Load} was measured after each deliberation using four adapted NASA-TLX items on 7-point Likert scales \cite{hart1988}.
    
    \item \textbf{Subjective Certainty} was reported on a 7-point scale when participants submitted both the initial and final opinions.
    
    \item \textbf{Perceived Participation Effects} included two 7-point manipulation-check items (Epistemic \& Procedural), plus three mechanism measures capturing the self-reported changes in thinking.
\end{itemize}

\subsubsection{Behavioral Trajectory}

As each deliberation unfolded, we analyzed timestamped interaction logs and opinion revision trajectories, tracking deliberation duration, total round count, agent turn count, timing of opinion revisions, and mode-specific changes such as threading, intervention, or speaker selection. We counted repeated interventions on the same utterance as separate events and counted each recorded opinion edit in the revision totals. For the event-level summaries, we pooled eligible events of each type across participants and sessions. 

\subsubsection{Qualitative Analysis}

Following prior HCI studies \cite{10.1145/3772318.3791157, Ma,  10.1145/3706598.3713979}, Braun and Clarke’s six-phase Reflexive Thematic Analysis \cite{braun2006} guided our analysis in surfacing recurring patterns across the post-condition and final semi-structured interviews, revealing their mental models and perceptions of each mode. 

\subsubsection{Statistical Analysis}
Given our within-subject design, we adopted nonparametric tests. We used Friedman tests~\cite{friedman1937} for omnibus comparisons across the four participation modes and two-sided Wilcoxon signed-rank tests~\cite{wilcoxon1945} for pairwise comparisons, with Holm correction applied within each outcome. For supplementary factorial analyses, we computed participant-level contrasts and tested them against zero using one-sample Wilcoxon signed-rank tests. These approaches accounted for repeated observations within participants without assuming normally distributed outcomes. While topic assignments and session order were counterbalanced using Latin squares, we further conducted robustness checks using linear mixed-effects models (Appendix~\ref{app:robustness}). For supplementary interaction analyses, we report mean contrasts with 95\% confidence intervals and apply Holm correction across the four interaction tests (Appendix~\ref{app:interaction}). Discussion duration and turn exposure were summarized descriptively rather than included as covariates, as both could themselves be affected by the assigned participation mode. 

%% file: sections/06-findings.tex
\section{Findings}

In this section, we report our findings regarding the three research questions: (RQ1) effects of human participation on multidimensional opinion evolution, (RQ2) the influence of different participation features on opinion trajectories, and (RQ3) relationship perception and participation preference. Prior to that, we first confirmed successful manipulation of Procedural Influence (Observer vs. Intervener; Contributor vs. Director) and Epistemic Influence (Observer vs. Contributor; Intervener vs. Director; all $p<.001$) using 7-point Likert-scale ratings collected after each participation mode. These checks validate the intended relative positioning of the four representative modes along the two dimensions. We also confirmed comparable topic familiarity and initial-opinion writing time across the four tasks, complementing the task-selection pre-study in Sec.~5.1 (using equivalence testing (TOST) \cite{lakens2017} with Cohen's $d=\pm.3$; all pairwise $p<.05$).

\subsection{RQ1: Effects of Human Participation on Opinion Evolution}

\begin{figure*}[t]
    \centering
    \includegraphics[width=0.90\linewidth]{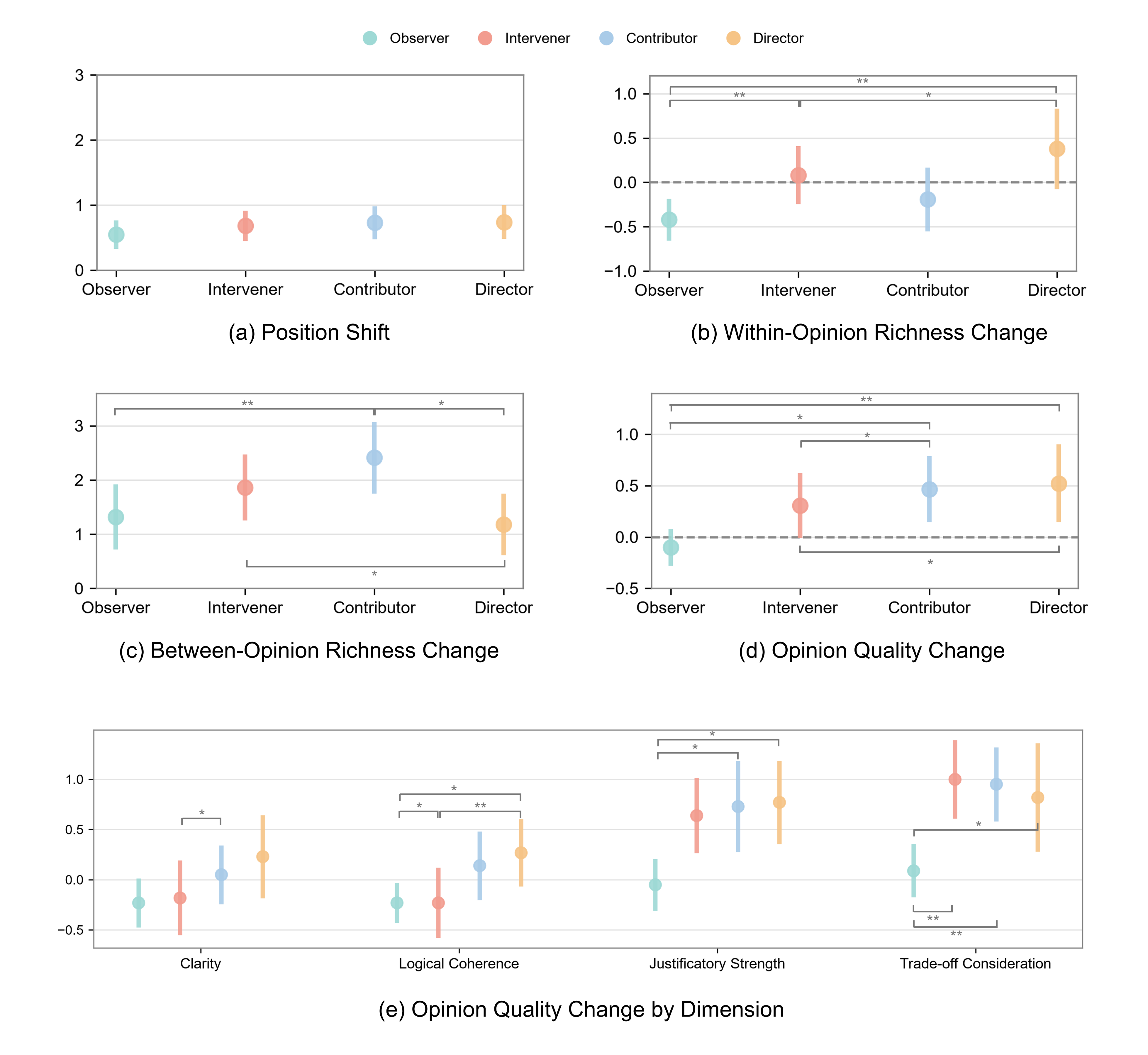}
    \caption{Effects of participation mode on multidimensional opinion evolution. Panels show changes in (a) position shift, (b) within-opinion richness, (c) between-opinion richness, (d) opinion quality, and (e) quality by dimension across four representative modes. Points indicate means and error bars indicate 95\% confidence intervals. Brackets denote significant pairwise Holm-adjusted comparisons (* $p < .05$, ** $p < .01$, *** $p < .001$). }
    \label{fig:re1}
    \Description{Effects of participation mode on multidimensional opinion evolution. Panels show changes in (a) position shift, (b) within-opinion richness, (c) between-opinion richness, (d) opinion quality, and (e) quality by dimension across four representative modes. Points indicate means and error bars indicate 95\% confidence intervals. Brackets denote significant pairwise Holm-adjusted comparisons (* p < .05, ** p < .01, *** p < .001)}
\end{figure*}

Generally, human participation did not uniformly amplify opinion evolution. Instead, different combinations of Procedural and Epistemic Influence shaped distinct dimensions of opinion evolution: Contributor favored divergent expansion across multiple perspectives, whereas Intervener and Director exhibited deeper, more convergent exploration along particular lines of thought. Figure~\ref{fig:re1} summarizes mode effects on multidimensional opinion evolution. 

\subsubsection{Position Shifts Remained Limited Across Participation Modes}

On the 0--3 scale detailed in Sec.~5.4.1, participants showed a mean position shift of only 0.69. Nearly half of the sessions showed no directional change (69/144, 47.9\%), while most of the remaining cases involved only minor strengthening or weakening (53/144, 36.8\%); substantial shifts were uncommon (20/144, 13.9\%), and few reversals were observed (2/144, 1.4\%). Overall, most sessions (84.7\%) showing no substantial directional change suggested that short-term Human-Agent Deliberation was unlikely to fundamentally redirect participants’ positions; instead, opinion evolution was primarily incremental rather than transformative within a single deliberation episode. The Friedman test did not detect a difference in position-shift scores across the four modes ($\chi^2(3)=1.13$, $p=.771$).

\subsubsection{Modes with Higher Procedural Influence Deepened Within-Opinion Elaboration}

Across all sessions, within-opinion richness changed little on average ($\Delta R_w=-.039$). However, this aggregate masked substantial divergence across participation modes. The difference across modes was significant ($\chi^2(3)=8.98, p=.029$). 

At the mode level, within-opinion richness showed a clear procedural split. Observer ($\Delta R_w=-.42$) and Contributor ($\Delta R_w=-.19$) decreased, whereas Intervener ($\Delta R_w=.08$) and Director ($\Delta R_w=.38$) increased. Notably, higher Procedural Influence consistently corresponded to greater within-opinion elaboration, both from Observer to Intervener (+.50) and from Contributor to Director (+.57). The procedural contrast was significant ($p = .008$), whereas the epistemic contrast was not ($p = .14$), consistent with greater within-opinion elaboration in Intervener and Director. 

Across 141 sessions, both supplementary matched-claim assessments showed positive mean changes in all four modes (Appendix~\ref{app:match}). The mean changes in human ratings and TAP component counts, respectively, were $+.02$ and $+.05$ for Observer, $+.42$ and $+.35$ for Intervener, $+.20$ and $+.13$ for Contributor, and $+.43$ and $+.39$ for Director. That is, persisting claims gained detail in Observer and Contributor even as their full-opinion averages declined. Intervener and Director showed larger mean gains under both assessments, consistent with the original measure computed on the same sessions. This may be because procedural control gave participants greater freedom to pursue specific considerations in depth, allowing them to ``sustain attention'' on points they ``desire to develop further,'' as P14 commented.

\subsubsection{Contributor Maximized Perspective Expansion}

The breadth of human opinions expanded across all sessions. The number of distinct sub-opinions increased from $M=2.58$ initially to $M=4.27$ ($\Delta R_b=1.69$), with expansion occurring across all four participation modes. Thus, although participants rarely changed their overall positions, Human-Agent Deliberation consistently introduced additional considerations into their final opinions. 

Interestingly, the expansion of opinion diversity did not increase with overall participation. Contributor produced the largest gain in between-opinion richness ($\Delta R_b=2.42$), followed by Intervener ($\Delta R_b=1.86$) and Observer ($\Delta R_b=1.31$), whereas Director showed the smallest gain ($\Delta R_b=1.18$). Contributor showed greater gains than Observer ($p=.008$) and Director ($p=.020$), and Intervener also showed greater gains than Director ($p=.041$, Fig.~\ref{fig:re1}(c)). The supplementary interaction analysis further supported this contrasting pattern across configurations (estimate $=-1.81$, 95\% CI $[-2.95,-.53]$, Holm-adjusted $p=.050$; Appendix~\ref{app:interaction}). Together with the preceding within-opinion results, this reveals a breadth--depth divergence in opinion richness, with Contributor (Lower Proc., Higher Epis.) expanding opinions across more considerations and Director (Higher Proc., Higher Epis.) concentrated elaboration of persisting claims. In Contributor, the expansion in breadth coexisted with modest gains in the depth of the claims participants carried forward (Sec.~6.1.2). Appendix~\ref{app:match} reports pre- and post-deliberation word counts, sub-opinion counts, and total TAP component counts by mode.

\subsubsection{Modes with Higher Epistemic Influence Showed Larger Quality Gains}

Across all sessions, overall opinion quality increased from $M = 4.23$ to $M = 4.53$ ($\Delta Q = .30$). This improvement was concentrated in substantive reasoning: justificatory strength increased by $.52$ and trade-off consideration by $.72$, whereas clarity ($-.03$) and logical coherence ($-.01$) remained virtually unchanged. Thus, deliberation strengthened the substance of participants' reasoning rather than merely its surface presentation. 

Quality gains differed significantly across participation modes ($\chi^2(3) = 13.43, p = .0038$). Director showed the largest descriptive improvement ($\Delta Q = .52$), closely followed by Contributor ($.47$) and Intervener ($.31$), whereas Observer was the only mode showing a decline ($-.10$). Factorial analysis further identified a significant effect in modes with Epistemic Influence ($p = .008$), but only a marginal procedural effect ($p = .078$). Consistently, quality gains were significantly larger under higher Epistemic Influence both from Observer to Contributor ($p = .011$) and from Intervener to Director ($p = .048$). Together, these results suggest that exposure alone could broaden what participants considered, but epistemic participation was associated with better-justified and more trade-off-aware opinions.

\subsubsection{Cognitive Load and Subjective Certainty}
\begin{figure*}[t]
    \centering
    \includegraphics[width=0.9\linewidth]{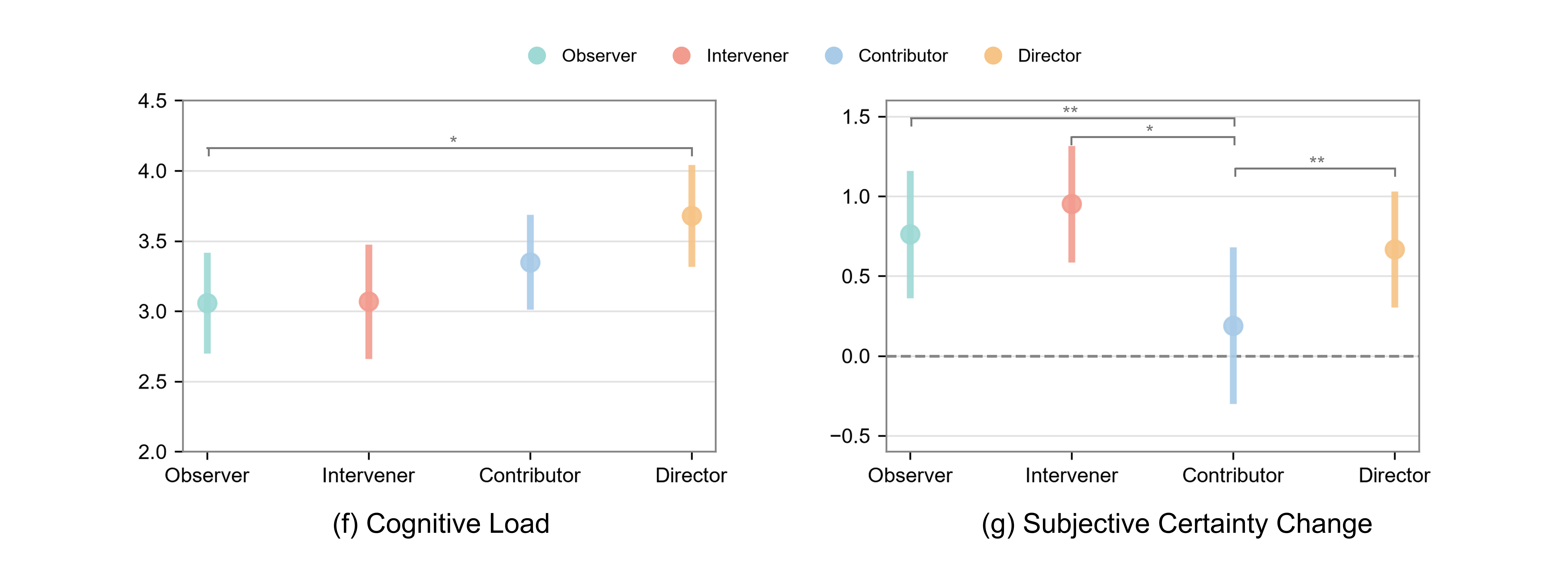}
    \caption{Cognitive load and subjective certainty across participation modes. Panels report (f) cognitive load and (g) subjective certainty change. Points indicate means and error bars indicate 95\% confidence intervals. Brackets denote significant pairwise comparisons (* $p<.05$, ** $p<.01$, *** $p<.001$).}
    \label{fig:re2}
    \Description{Cognitive load and subjective certainty across participation modes. Panels report (f) cognitive load and (g) subjective certainty change. Points indicate means and error bars indicate 95\% confidence intervals. Brackets denote significant pairwise comparisons (* p<.05, ** p<.01, *** p<.001).}
\end{figure*}

Cognitive load was lowest and nearly identical in Observer ($M = 3.06$) and Intervener ($M = 3.07$), increased in Contributor ($M = 3.35$), and peaked in Director ($M = 3.68$, vs. Observer, $p=.044$, Fig.~\ref{fig:re2}(f)). Procedural intervention alone introduced little additional load, whereas direct epistemic participation was consistently more demanding, with the combined demands of contributing and coordinating highest in Director (Figure~\ref{fig:re2}).

In contrast, certainty increased most in Intervener ($\Delta C = .94$), followed by Observer ($.75$) and Director ($.67$), but changed little in Contributor ($.19$). Differences across modes were significant ($\chi^2(3) = 11.49, p = .009$). Contributor showed significantly smaller certainty gains than Director ($p = .002$), Observer ($p = .005$), and Intervener ($p = .014$), whereas the other three modes did not differ significantly. Factorial analysis further showed a significant effect of Epistemic Influence ($p = .043$) with smaller certainty gains, and a marginal procedural effect ($p = .059$). That is, the mode that produced the broadest expansion and substantial quality improvement nevertheless failed to bolster participant certainty.

Subjectively, both perceived participation and perceived thinking improvement increased monotonically from Observer through Intervener and Contributor to Director, while measured outcomes diverged across modes. More participation therefore felt more beneficial, but did not produce uniformly greater opinion evolution. Instead, the four configurations exhibited distinct profiles of opinion evolution: Contributor favored breadth expansion, Intervener and Director showed greater within-opinion elaboration, and Director involved the highest cognitive load without maximizing all dimensions of opinion evolution.

\subsection{RQ2: Participation Features and Opinion Evolution Trajectories}

Building on Sec.~6.1, we next shift from outcome-level comparisons to the temporally unfolding trajectories through which specific participation functions shape opinion evolution. We focus on free-text contribution, local intervention, and speaker selection—three representative participation functions instantiated in our probe and recurrently identified across systems in our scoping review. Using timestamped interaction logs and externalized opinion trajectories, we trace how participants used these functions to enter and reconfigure different activities in our deliberation process model (Sec.~3.1), thereby shaping how opinions evolved over time. Table~\ref{tab:deliberation-exposure} summarizes discussion duration and turn counts across modes.

\subsubsection{Free-Text Contribution Fostered Broad, Absorptive Reflection}

Free-text contribution draws participants into the deliberation as active epistemic participants. Although free-text contributions occurred less frequently than local interventions (3.38 contributions in Contributor and 2.22 contributions in Director vs.\ 5.26 interventions in Intervener), these sessions lasted longer, especially in Contributor ($M=23.20$ min). Moreover, opinion revision continued further into the discussion in the two modes supporting free-text contribution: the final revision occurred at 93\% of the discussion trajectory in Contributor and 90\% in Director, compared with 82\% in Intervener and 67\% in Observer. This suggested that free-text participation sustained participants' cognitive engagement further into the deliberation.

Once participants' own views entered with free-text contribution, subsequent agent responses became markedly more consequential for reflection. Participants spent much longer engaging with responses to their own contributions (107.8 s on average) and were more likely to refine their opinions afterward (81.04\%, $94/116$), compared with ordinary agent utterances (34.9 s; 53.22\%, $438/823$). Free-text participation elicited more frequent opinion reshaping (10.01 revisions in Contributor and 10.03 in Director), compared with non-free-text modes (4.46 in Observer and 8.90 in Intervener). This suggests a mutually reinforcing cycle between contribution and reflection, which helps explain the broader perspective uptake observed in Contributor.

As P10 put it, ``[Being able to speak freely] made me feel like I was part of the discussion. I felt responsible for thinking seriously---I couldn't just zone out.'' By drawing users from spectators into the discussion, free-text contribution put their own views up for consideration, response, and comparison by others, inviting them to re-examine their thinking. In our study, participants framed this Epistemic Influence as a peer-like dialogue rather than an imposition, encouraging more receptive engagement with diverse perspectives.

\subsubsection{Local Intervention Concentrated Attention on Unresolved Points}

Participants used local interventions diagnostically, primarily when an unfolding argument left a specific uncertainty, disagreement, or ambiguity. Unlike full free-text contributions, local interventions favored more frequent targeted engagement with specific details. Consequently, modes supporting local intervention involved more total turns (Intervener: 16.03; Director: 16.17) and more intervention actions (5.26 in Intervener), compared with modes without such Procedural Influence (Observer: 9.22; Contributor: 13.86, with 3.38 free-text contributions in Contributor). Specifically, local intervention consisted of Clarify (37\%), Challenge (27\%), Example (22\%), and Evidence (14\%) across $192$ interventions, occurring especially in the middle and later stages of discussion. 

This targeted attention fostered deeper dives into specific points, rather than broad synthesis. Local intervention, though less than free-text contribution, still elicited longer engagement with responses to participants’ inquiries (45.0 s vs. 34.9 s for general agent utterances), with opinion revisions following 70.83\% (across $192$ interventions, vs. 53.22\% across $823$ general utterances) of these responses. Log analysis further showed that these revisions mainly deepened existing claims through trade-off consideration, added evidence, or concrete examples, aligning with the increase in within-opinion richness reported in Sec.~6.1. 

Local intervention gives users procedural authority over where deliberation should spend attention, without giving them epistemic authorship over what new content enters the deliberation. It is not adding, but zooming in. Offering a ``scaffolding'' (P7), it helped users ``see an issue more clearly'' (P7), yet felt like a ``shackle'' (P13) when it came to sparking new ideas.

\subsubsection{Speaker Selection Filtered Exposure}
In Director, humans replaced the agent moderator and were required to coordinate the deliberation. In practice, this selection functioned as an exposure filter: users disproportionately favored speakers whose perspectives they preferred to hear. Repeated selections often concentrated on the same stance, with a single agent receiving 64.8\% (all percentages averaged across participants, $N=36$) of selections among three available agents. Favored speakers also received more attention: participants spent 47.0 s on their utterances and revised their opinions afterward in 58.0\% of cases, compared with 32.6 s and 50.2\% for other agents. More specifically, interviews suggested that favored speakers varied by preference. For most, they were agents whose views aligned with their own, whereas a smaller group deliberately favored agents holding opposing views (P4, P17, etc.). This selective pattern was also reflected in Director’s richness results. 

In fact, such bias appeared across all modes: Observers would ``pretend not to see'' dissimilar views (P16, P35); Contributors often treated opposing views as positions to rebut; and Interveners tended to probe points that ``really struck a chord'' with them (P17). In Director, however, speaker selection moved this bias upstream---from selective engagement after exposure to selective filtering before exposure. In other words, those ``less-favored agents'' contributed disproportionately less, even when their perspectives might have been more beneficial, thus potentially constraining between-opinion richness. As P29 noted, ``I just kept not choosing that [opposing agent]... Being validated by others made me feel more certain, and I didn't really face any consequences for that [imbalance among agents].''

Speaker selection also imposed substantial cognitive burden and, for some participants, even devolved into perfunctory control. Director produced the highest Cognitive Load (3.68, with Operational Demand elevated to 4.53), and interviews explicitly attributed this burden to managing the discussion itself (P6, P10, P11, P31, etc.). When layered onto managing the overall deliberation, epistemic engagement could become distracted or overloaded. For some participants, this forced orchestration even reduced to perfunctory control: when uncertain or fatigued, they selected agents ``randomly'' (P5, P22) or simply ``went through the motions'' (P20). Therefore, coordination became useful only when participants had a clear steering intention or sufficient cognitive bandwidth; otherwise, the same control became a decision obligation and could ultimately collapse.

\subsection{RQ3: Perceived Human-Agent Relationships and Participation Preferences}

This section explores how humans understood their relationships with agents across different forms of participation, and how these experiences shaped their preferences.

\subsubsection{Participation Repositioned Humans in the Deliberative Relationship}

Participation reshaped how humans understand their relationship with agents. Observers commonly cast themselves as detached audiences, likening the experience to ``listening to a lecture,'' (P14, P31) ``reading materials,'' (P25) or acting as a ``meeting recorder.'' (P15) Interveners instead occupied a more evaluative or interrogative role, describing themselves as ``reviewers,'' (P3, P36) ``mentors,'' (P27) ``Socratic questioners,'' (P10) or even someone ``marking assignments'' (P15). Contributors more often positioned themselves as peers or group members, using terms such as ``teammates,'' (P2, P13) ``colleagues,'' (P14, P25) or ``people in the same meeting'' (P34); some also described themselves as ``debaters trying to persuade others'' (P10). Directors most consistently perceived themselves as ``leaders,'' (P15, P17) ``bosses,'' (P1, P29) or ``orchestrators,'' (P14) with agents becoming ``helpers'' (P27) or ``staff'' (P29) serving the direction they wanted the discussion to take.

Across these metaphors, two distinct forms of relational repositioning emerged: modes offering Procedural Influence primarily shifted human authority vertically, whereas those supporting Epistemic Influence shifted human membership horizontally. Put simply, Procedural Influence concerns whether users felt above the deliberation; Epistemic Influence concerns whether they felt inside it. Procedural Influence introduced hierarchy by enabling humans to shape how others participated: agents increasingly became ``subordinates'' to be directed, rather than peers whose contributions simply unfolded alongside the user. Epistemic Influence, in contrast, brought users’ thinking into the shared conversation, where it could be recognized, challenged, and answered alongside agents’ views. 

Notably, these imagined metaphors did not imply that participants regarded agents as genuinely equal peers. Even when described as ``teammates'' or ``colleagues,'' agents were repeatedly questioned for lacking the capacity to form deep, self-originated views, instead producing ``constructed'' perspectives. Thus, agents could occupy social roles without being perceived as independent social actors.

\subsubsection{Participation Preferences Were Situational}

Although perceived participation clearly increased across the four modes, participants' preferences did not follow the same gradient. Instead, preferences were widely distributed, with no single mode consistently favored across users. Director was favored for its high degree of autonomy and control, allowing confident users to decide where to direct attention, yet became burdensome and disorienting when users lacked a clear overall understanding. Contributor appealed to participants because it enabled substantive cognitive participation without requiring much responsibility for organizing the discussion. ``I just wanted to focus on thinking seriously... I didn't want to manage everything,'' as P3 mentioned. However, participants also frequently noted that opportunities to speak did not always arrive when they wanted them: ``I wanted to speak but sometimes couldn't, which was actually more frustrating [than just observing].'' (P15). Despite providing directional scaffolding, Intervener left participants in an in-between position: local intervention gave them ``a chance to point out where the question is,'' (P8) but ``not to fully express what I wanted instead'' (P8). Observer also had a clear group of supporters, who valued its low-effort way of quickly building a basic understanding of unfamiliar issues. Overall, humans did not seek the greatest degree of participation, but the participation that best matched the current context and their evolving needs, as discussed further in Sec.~7.4.

%% file: sections/07-discussion.tex
\section{Discussion}

\subsection{Reconceptualizing Human Participation: An Allocation, Not a Scalar} 

Different participation rights are not interchangeable units of the same underlying resource. Participation, therefore, should not be understood as a single scalar ranging from ``less'' to ``more,'' nor should greater permission be equated with more effective participation. Rather, participation is a configuration of the influence humans exert over different dimensions of deliberation. Across proliferating systems under the Human-Agent Deliberation paradigm, diverse affordances do not simply add ``more participation.'' Instead, they redistribute human influence over content exchange, deliberative progression, and attention allocation, thereby reshaping participation itself. This shifts the design question from how much participation to provide to where human influence should enter the deliberative process. 

Similarly, opinion evolution, as an outcome of deliberation, should not be treated as a single magnitude. As our findings show, it is not captured by position shift alone; rather, different participation modes redistribute change across distinct dimensions of opinion. For example, Contributor showed the largest increase in opinion diversity but added limited in-depth elaboration, making such evolution difficult to judge as simply ``better'' or ``worse'' than those in Intervener. Hence, opinion evolution should be evaluated as a multidimensional profile rather than collapsed into a single improvement score. Accordingly, future Human-Agent Deliberation systems should make explicit which cognitive outcome they seek to cultivate. For instance, an ideation system expanding broad considerations and a writing-assistant system deepening targeted claims may both support meaningful evolution, but toward different cognitive ends. 

\subsection{Cognitive Ownership and Attention Allocation} 

In the modes that supported sustained epistemic participation, contributing a view and receiving a direct response may have fostered cognitive ownership by turning users’ own reasoning into part of the shared deliberative object. Users were no longer merely evaluating others’ arguments from the outside, but had to articulate, maintain, and account for their own positions. Contribution itself stimulates users to organize internal thoughts into an explicit position and consider how it stands against competing views. More importantly, direct responses from agents made subsequent information personally consequential, transforming mere exposure into broader, more absorptive uptake. Relationally, participants in Contributor positioned humans and agents more as collaborative peers, which makes deliberation more reciprocal than curatorial and favors broad engagement over selective attention. However, this epistemic parity could also become defensive: some users felt ``an urge to persuade others''. This indicates that some quality gains may arise not only from openness to others, but also from the pressure to defend and repair one’s own claims. The longer discussions in Contributor may also have given participants more time to consider additional perspectives, contributing to its larger breadth gain. Participants in Contributor also reported frustration with waiting to speak (Sec.~6.3.2), which can help explain the smaller gain in subjective certainty in this mode. This could inspire future designs to grant users some degree of Procedural Influence alongside the ability to contribute their own views (e.g., allowing users to request a speaking turn in our probe). 

Unlike injecting new cognitive content, features supporting procedural participation---from intervention and threading to redirecting and speaker selection---primarily give users control over what deserves further attention. It makes exposure, the process shaping opinion trajectory, selective, directing attention toward unresolved or valued points to facilitate more convergent exploration. This steering progressively narrows the deliberation: once a concern is selected, subsequent reasoning is recursively organized around it. The higher total turn counts in Intervener and Director may have given participants more opportunities to revisit existing claims. The same mechanism also helps explain why certainty need not come from knowing more, but from closing unresolved gaps. 

Therefore, future interfaces should distinguish between affordances that invite users into the epistemic exchange and those that help steer attention within it, instead of collapsing both into a generic user control. The design challenge is to support cognitive ownership without overload, and attentional probing without premature narrowing. 

\subsection{Procedural Participation Can Reconfigure Epistemic Participation}

Procedural and epistemic participation are analytically distinguishable, but they need not operate independently. With epistemic participation, humans engage with a discussion that is already unfolding. This influences how they think about the content, but leaves as given which voices are present, where the discussion is heading, and what deserves further attention. However, procedural participation allows humans to shape those conditions themselves. Rather than simply participating more in the content, it allows them to decide what should be produced next, which perspectives should be exposed, and which lines of discussion should continue. In this sense, epistemic participation operates within particular moments of exchange; procedural participation reorganizes those exchanges over the deliberation.

Restricted to Epistemic Influence, humans can only affect the deliberation by engaging more deeply with its content. However, once procedural control is introduced, a more leveraged route becomes available. Instead of adapting to the discussion, users can reshape it without engaging equally with the deliberation they are given. Drawing on prior findings in human–human interactions \cite{tost2012power, see2011detrimental}, such greater power may be associated with a reduced willingness to take advice from others. Therefore, procedural participation is not simply added on top of epistemic participation; it changes how epistemic participation itself is exercised, and with it, how opinion evolution unfolds.

Procedural participation can organize how Epistemic Influence happens. Our quantitative findings in Sec.~6.1 may partly reflect how their turn-taking and moderation rules shaped epistemic participation. It can be explained as follows. A deliberation may contain multiple epistemic encounters---perspectives that may be heard, challenged, followed up, or ignored. Epistemic participation works within each individual encounter, shaping how humans evolve through a given exchange. Procedural participation operates across them, determining which encounters are brought forward, sustained, redirected, or cut off. It is therefore not simply another form of participation alongside epistemic participation, but part of what configures the epistemic environment in which that participation takes place. The requirement to choose a speaker every round may also have contributed to Director's higher cognitive load, consistent with participants' accounts of the effort of managing the discussion (Sec.~6.2.3). This also aligns with the metacognitive demands of generative AI use identified by Tankelevitch et al. \cite{10.1145/3613904.3642902}. Future design should consider not only how much procedural control to provide, but how far it should be allowed to reorganize the epistemic environment. For example, systems could mitigate selective exposure when granting Procedural Influence (e.g., adding a ``Hear another perspective'' prompt when Director repeatedly select the same agent in our probe).

\subsection{From More Participation to Goldilocks Participation}

\begin{figure*}[htbp]
    \centering
    \includegraphics[width=\linewidth]{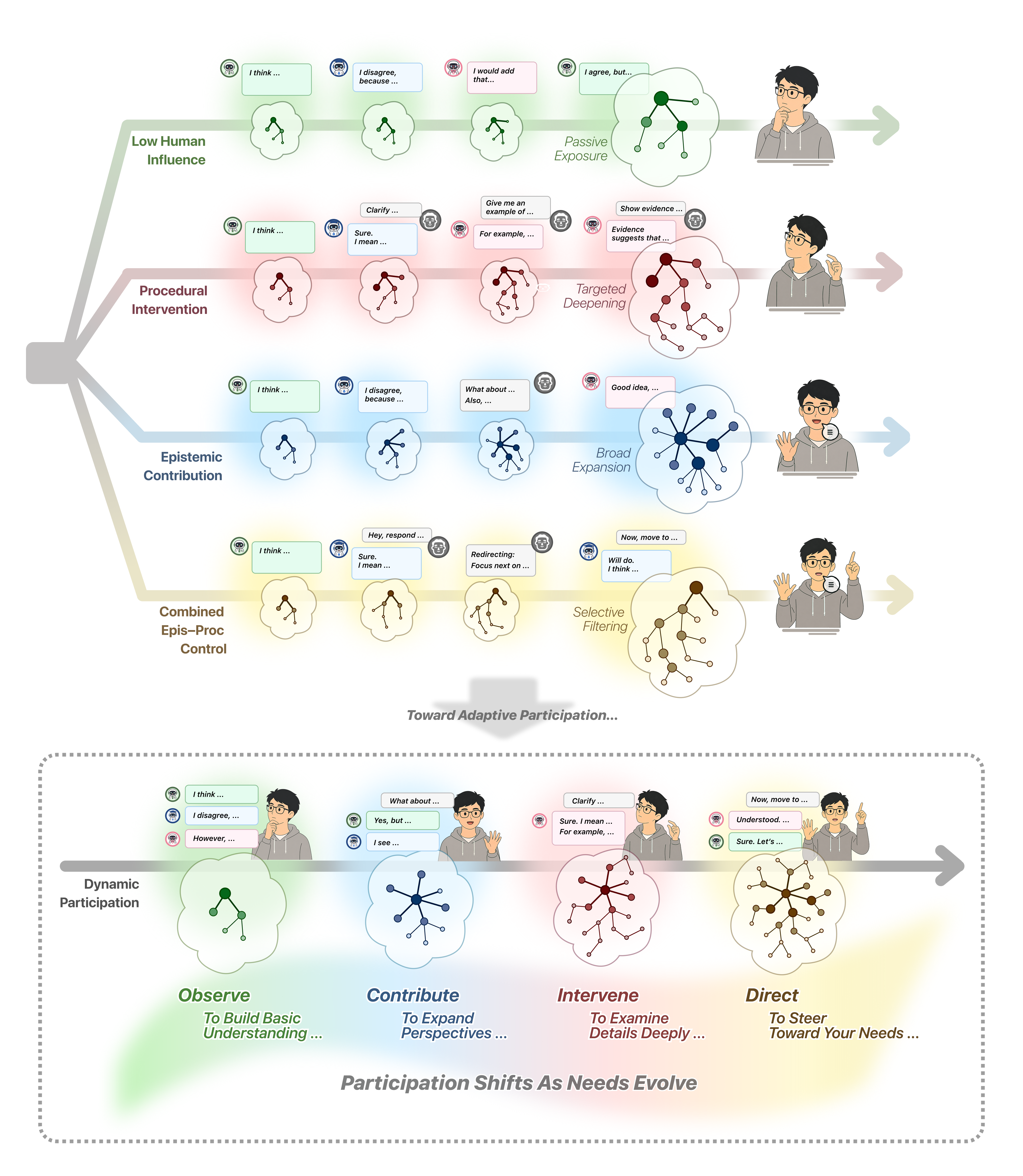}
    \caption{Toward dynamic ``Goldilocks participation'' in the Human-Agent Deliberation paradigm. Drawing on the distinct patterns observed across our four participation modes, we illustrate a hypothetical progression from passive exposure and broad expansion to targeted deepening and selective steering. Future systems can dynamically shift among different influence allocations (i.e., dynamic participation) as users’ task states, cognitive needs, and participation preferences evolve.}
    \label{fig:dis}
    \Description{Toward dynamic ``Goldilocks participation'' in the Human-Agent Deliberation paradigm. Drawing on the distinct patterns observed across our four participation modes, we illustrate a hypothetical progression from passive exposure and broad expansion to targeted deepening and selective steering. Future systems can dynamically shift among different influence allocations (i.e., dynamic participation) as users’ task states, cognitive needs, and participation preferences evolve.}
\end{figure*}

More participation was not inherently better. According to our qualitative results in Sec.~6.3, preferences did not increase monotonically with perceived participation, and no participation configuration emerged as universally preferable. Thus, the design goal should be to provide the form of influence that best fits the situation. We refer to this as ``\textit{Goldilocks participation}'': not a moderate amount of participation, but the allocation of Procedural and Epistemic Influence that best matches the user’s current cognitive need. Building on our findings, such a fit may depend on current task state, user’s cognitive state, and their participation preference. 

First, the current task state shapes what kind of participation is cognitively useful. Inherently, tasks differ in complexity and in whether they call for broad exploration (e.g., ideation) or focused refinement (e.g., decision-making). Also, these needs may even shift across different stages of the same task. Second, the user’s cognitive state shapes the sequencing and availability of different participatory influence. When users are overloaded or still lack a clear mental model, preserving epistemic engagement may be more crucial than adding orchestration demands that will drain their attention from thinking. While existing works advocate controlling agent participation in group conversations \cite{10.1145/3708359.3712089, 10.1145/3772318.3791560}, our findings further highlight the potential burden of exercising such control. Once they develop a clearer overview, stronger Procedural Influence can be gradually returned so that the deliberation better follows their own priorities. Third, participation preference also shapes the threshold of ``Goldilocks participation''. Some may want to express without organizing, others may value deciding where the deliberation goes, while others may prefer low-effort observation. In our study, we also found users’ familiarity with AI tools may shape their participation preferences.

As discussed above, the ``Goldilocks participation'' itself is not fixed, but shifts as current states evolve. We therefore propose an illustrative sequence of participation shifts as a design hypothesis. When users first approach an unfamiliar issue, strong procedural control may offer little value and instead create orchestration burden; observer-like participation may be more useful for building an initial understanding. When this foundation is formed, contributor-like participation can support broader exploration, as articulation and reciprocal responses encourage absorptive engagement before converging too early. As this landscape becomes richer, users may begin to encounter unresolved points or recognize that particular considerations require deeper examination. At this stage, intervener-like participation can shift attention from breadth toward targeted probing and local closure. Finally, when users gain sufficient command of the task, director-like control becomes more valuable: users can selectively filter perspectives, allocate attention, and steer deliberation toward their own priorities. As illustrated in Fig.~\ref{fig:dis}, participation can therefore become dynamic throughout Human-Agent Deliberation.

By sensing signals such as emerging uncertainty, orchestration overload, or clear steering intent, future systems under the Human-Agent Deliberation paradigm could selectively surface or relax diverse forms of Procedural and Epistemic Influence. The goal is to smoothly hand over the right form of participation to the user at the right moment, thereby fostering dynamic ``Goldilocks participation''. Importantly, our four participation modes should not be understood as fixed templates, but as experimental probes of representative allocations of influence. Although future systems may span various domains, they can treat the allocation of participatory influence as fluid states that users can enter, leave, or combine as their needs change. 

\subsection{Limitations and Future Work}
Our study has several limitations. First, we intentionally selected domain-diverse but deliberatively comparable open-ended tasks to reduce task-related variation across comparisons, and therefore did not systematically vary task complexity or task type. Future studies could examine whether Procedural and Epistemic Influence operate differently across tasks with varying difficulty or task types (e.g., information synthesis, content authoring, risk assessment). Second, our research probe was deliberately streamlined and scenario-light, retaining only mechanisms directly related to deliberative exchange so that human participation could remain the primary experimental variable. However, in real-world Human-Agent Deliberation systems, participation will inevitably interact with domain-specific workflows and task requirements (e.g., decision-making, creative design, sensemaking), potentially producing more complex interplay of influence and corresponding patterns of opinion evolution. Examining such situated interactions therefore represents an important next step. Third, the four participation modes function as representative probes derived from recurring configurations identified in our theory-informed scoping review. Yet, Procedural and Epistemic Influence are not inherently binary; our high--low distinctions provide a tractable abstraction of common regions in a richer and more continuous participation space. Our comparisons capture differences among representative configurations derived from existing systems, where interaction affordances, turn-taking rules, and moderation responsibilities can vary together. Future work could test whether these patterns of opinion evolution recur when comparable allocations of participatory influence are implemented differently, and could examine finer-grained or dynamically changing allocations of influence. Finally, our study focused on opinion evolution within a single deliberative episode. Longer-term and cross-session opinion changes resulting from sustained exposure to agents remain to be explored. 

As discussed, future work should move toward dynamically reconfigurable participation, allowing Procedural and Epistemic Influence to shift as users’ cognitive needs and task states evolve. We are investigating how such transitions can be adaptively coordinated, moving Human-Agent Deliberation toward fluid, context-sensitive participation. 

%% file: sections/08-conclusion.tex
\section{Conclusion}

As systems under the Human-Agent Deliberation paradigm emerge, this work examined how human participation shapes their opinion evolution within this process. We conceptualized participation as the allocation of humans' Procedural and Epistemic Influence, derived four representative modes (i.e., Observer, Intervener, Contributor, and Director) and evaluated their opinion evolution in a 36-participant within-subject study. Our findings show that more participation does not uniformly produce more opinion evolution. Contributor exhibited the greatest expansion of opinion breadth, whereas Intervener and Director showed greater elaboration of existing claims. Behavioral analysis and interviews suggest that cognitive ownership and attention allocation help explain these patterns. In Director, greater control over speaker selection was accompanied by selective exposure and higher cognitive burden. These findings inform our proposal for dynamic “Goldilocks participation,” adapting human influence allocation to users' evolving needs. 

%% file: sections/appendix.tex
\raggedbottom

\section{Theory-Informed Scoping Review Details}
\label{app:coding}

\subsection{Search Strategy}

We searched the ACM Digital Library, IEEE Xplore, and Google Scholar using five query groups:

\begin{enumerate}
    \raggedright
    \item (\texttt{"multi-agent"} OR \texttt{"LLM agent"} OR \texttt{"role-playing agent"} OR \texttt{"AI-assisted"}) AND (\texttt{"deliberation"} OR \texttt{"discussion"} OR \texttt{"argumentation"} OR \texttt{"debate"} OR \texttt{"dialogue"})
    
    \item (\texttt{"human-agent"} OR \texttt{"human-AI"} OR \texttt{"human-LLM"}) AND (\texttt{"deliberation"} OR \texttt{"discussion"} OR \texttt{"debate"})
    
    \item \texttt{"human-agent"} AND (\texttt{"collaboration"} OR \texttt{"interactive system"})
    
    \item (\texttt{"multi-agent"} OR \texttt{"human-agent"} OR \texttt{"human-AI"} OR \texttt{"human-LLM"}) AND (\texttt{"brainstorming"} OR \texttt{"sensemaking"} OR \texttt{"creativity"} OR \texttt{"decision making"} OR \texttt{"critical thinking"})
    
    \item (\texttt{"human participation"} OR \texttt{"human role"} OR \texttt{"intervention"}) AND (\texttt{"multi-agent"} OR \texttt{"mixed initiative"})
\end{enumerate}

\subsection{Inclusion and Exclusion Criteria}

\begin{table}[!htbp]
\caption{Literature screening process.}
\label{tab:screening-process}
\centering
\small
\setlength{\tabcolsep}{4pt}
\renewcommand{\arraystretch}{1.15}
\begin{tabularx}{\linewidth}{@{}>{\raggedright\arraybackslash}p{0.23\linewidth} >{\raggedright\arraybackslash}X r@{}}
\toprule
\textbf{Stage} & \textbf{Screening} & \textbf{Remaining} \\
\midrule
Initial retrieval & -- & 375 \\
Duplicate or non-archival removal & Removed duplicates and non-archival publications & 292 \\
Title screening & Excluded papers clearly outside HCI, without human--AI interaction, or focused solely on technical multi-agent methods & 220 \\
Abstract screening & Applied inclusion criteria below; excluded review papers and simple question--answer systems without substantive iterative human--agent exchange; two papers were inaccessible & 85 \\
Full-text screening & Excluded insufficiently specified interactive systems, experimental agent simulations without substantive human interaction, non-open-ended tasks, and systems using multiple agents primarily as technical tools rather than cognitive collaborators & 61 \\
Snowballing & Backward/forward snowballing and previously identified relevant work added five papers & \textbf{66} \\
\bottomrule
\end{tabularx}
\Description{This table shows the stages of the literature screening process and the number of papers remaining at each stage. Screening reduced the initial 375 records to 61 papers. Snowballing added five papers, bringing the final corpus to 66.}
\end{table}

During abstract screening, papers were retained when they satisfied:

\begin{enumerate}
    \item \textbf{System:} An interactive system with one human and multiple AI agents.
    \item \textbf{Task:} An open-ended cognitive task rather than an objectively verifiable problem.
    \item \textbf{Human Role:} Human participation constituted an actual part of the interaction design, rather than only an application context, deployment consideration, or future direction.
    \item \textbf{Codeability:} Sufficient information about human--agent interactions for subsequent interaction coding.
    \item \textbf{Joint Task:} Humans and agents collaboratively contributed to the same task through iterative reasoning, discussion, or exploration, rather than agents serving only as evaluators, opponents, or task-execution tools.
\end{enumerate}

\subsection{Corpus and Coding Results}

The final 66-paper corpus was coded in four stages:

\begin{enumerate}
    \item \textbf{Basic Metadata:} title, URL, publication venue, year, and task context.
    \item \textbf{Feature Extraction:} concrete interaction features through which humans participated in the multi-agent system.
    \item \textbf{Dimension Coding:} \textit{Procedural Influence} and \textit{Epistemic Influence} (High/Low), following Sec.~3.2.
    \item \textbf{Mode Induction:} Observer, Intervener, Contributor, or Director.
\end{enumerate}

\begin{table*}[tp]
\caption{Coding structure used for the final literature corpus.}
\label{tab:corpus-coding-structure}
\centering
\small
\setlength{\tabcolsep}{5pt}
\renewcommand{\arraystretch}{1.15}
\begin{tabularx}{\linewidth}{@{}l l >{\raggedright\arraybackslash}X l l >{\raggedright\arraybackslash}p{0.16\linewidth} >{\raggedright\arraybackslash}p{0.16\linewidth} l@{}}
\toprule
\textbf{No.} & \textbf{Title} & \textbf{Metadata} & \textbf{Task} & \textbf{Features} & \textbf{Procedural Influence} & \textbf{Epistemic Influence} & \textbf{Mode} \\
\midrule
-- & -- & URL, venue, year & -- & -- & -- & -- & -- \\
\bottomrule
\end{tabularx}
\Description{This table shows the coding template for the literature review. It records each paper’s title, metadata, task, interaction features, procedural and epistemic influence ratings, and assigned participation mode.}
\end{table*}

The complete 66-paper corpus and corresponding coding results are provided in the supplementary materials.

\section{System Operationalization Configuration}
\label{app:system}

\subsection{Deliberation Configuration}

\begin{table}[!htbp]
\caption{Shared deliberation configuration across participation modes.}
\label{tab:deliberation-configuration}
\centering
\small
\setlength{\tabcolsep}{4pt}
\renewcommand{\arraystretch}{1.15}
\begin{tabularx}{\linewidth}{@{}>{\raggedright\arraybackslash}p{0.27\linewidth} >{\raggedright\arraybackslash}X@{}}
\toprule
\textbf{Configuration} & \textbf{Details} \\
\midrule
Deliberation participants &
\begin{itemize}[leftmargin=*,nosep]
    \item \textbf{Observer:} 3 agent deliberators + agent moderator
    \item \textbf{Intervener:} 3 agent deliberators + agent moderator
    \item \textbf{Contributor:} 3 agent deliberators + 1 human deliberator + agent moderator
    \item \textbf{Director:} 3 agent deliberators + 1 human deliberator + human moderator
\end{itemize}
\\

Termination &
Participants ended the deliberation when feeling that either the discussion or their own thinking yielded little progress. No constraints were imposed on the number of rounds, session duration, or reaching consensus.
\\
\bottomrule
\end{tabularx}
\Description{This table summarizes who deliberated and moderated in each participation mode. All four modes included three agent deliberators. The human joined as a deliberator in Contributor and Director and served as moderator in Director. Participants decided when to end each discussion.}
\end{table}

\subsection{Agent Moderator Configuration}

\begin{table}[!htbp]
\caption{Agent moderator configuration.}
\label{tab:moderator-configuration}
\centering
\small
\setlength{\tabcolsep}{4pt}
\renewcommand{\arraystretch}{1.15}
\begin{tabularx}{\linewidth}{@{}>{\raggedright\arraybackslash}p{0.27\linewidth} >{\raggedright\arraybackslash}X@{}}
\toprule
\textbf{Configuration} & \textbf{Details} \\
\midrule
Role &
Neutral chair for procedural fairness and turn allocation. \\

Inputs &
Topic, conversation context, available speakers, and turn history. \\

Rules &
Maintain balanced participation, avoid consecutive turns by the same speaker, prioritize explicitly requested respondents, and remain neutral. \\

Output &
Selected \texttt{next\_speaker} with a concise rationale. \\
\bottomrule
\end{tabularx}
\Description{This table describes the agent moderator’s role, inputs, rules, and output. The moderator used the topic and discussion history to select the next speaker and give a brief rationale, while balancing speaking opportunities and prioritizing explicitly requested respondents.}
\end{table}

\subsection{Agent Deliberator Configuration}

\begin{table}[!htbp]
\caption{Shared configuration for all agent deliberators.}
\label{tab:deliberator-configuration}
\centering
\small
\setlength{\tabcolsep}{4pt}
\renewcommand{\arraystretch}{1.15}
\begin{tabularx}{\linewidth}{@{}>{\raggedright\arraybackslash}p{0.27\linewidth} >{\raggedright\arraybackslash}X@{}}
\toprule
\textbf{Configuration} & \textbf{Details} \\
\midrule
Role consistency &
Respond strictly according to the assigned persona and maintain a stable core stance. \\

Context use &
Build directly on prior speakers' concrete claims and prioritize explicitly directed questions. \\

Reasoning style &
Use persona-based reasoning, including mechanisms, constraints, or counterarguments. \\

Opinion updating &
If refining a prior view, explicitly state what changed and why. \\
\bottomrule
\end{tabularx}
\Description{This table summarizes the instructions shared by all agent deliberators. Agents maintained their assigned perspectives, responded to prior claims and directed questions, supported their reasoning with examples or counterarguments, and explained any revisions to their views.}
\end{table}

\begin{table*}[tp]
\caption{Agent personas used across the four deliberation tasks.}
\label{tab:agent-personas}
\centering
\small
\setlength{\tabcolsep}{5pt}
\renewcommand{\arraystretch}{1.15}
\begin{tabularx}{\linewidth}{@{}l l >{\raggedright\arraybackslash}p{0.24\linewidth} >{\raggedright\arraybackslash}X@{}}
\toprule
\textbf{Task} & \textbf{Agent} & \textbf{Role} & \textbf{Core Perspective} \\
\midrule

T4 & Sophia & Management Consultant &
Favors objective, measurable, and traceable promotion criteria to improve organizational fairness and efficiency. \\

T4 & Olivia & Organizational Psychologist &
Emphasizes long-term capabilities such as teamwork, leadership potential, creativity, and employee development. \\

T4 & Daniel & Senior Employee Representative &
Emphasizes fairness, recognition of non-measurable contributions, employee motivation, and organizational trust. \\

\midrule

T5 & Ethan & Urban Planner &
Views transportation policy as part of long-term urban planning and favors reducing car dependence through systemic planning. \\

T5 & Victoria & Urban Economist &
Emphasizes cost--benefit trade-offs, economic vitality, and incentive-based policy mechanisms. \\

T5 & Grace & Resident Representative &
Emphasizes mobility needs, accessibility, social equity, and heterogeneous impacts across resident groups. \\

\midrule

T6 & Lee & Data Privacy Expert &
Prioritizes privacy rights, meaningful consent, data minimization, proportionality, and accountability. \\

T6 & Amy & Technology Product Lead &
Seeks practical trade-offs between personalization and privacy through product and technical mechanisms. \\

T6 & Jimmy & Technology Consumer &
Emphasizes long-term user trust, sustainable business models, and transparent value exchange around data use. \\

\midrule

T10 & Henry & Corporate Recruiter &
Emphasizes foundational technical competence, verifiable skills, and the ability to independently evaluate AI outputs. \\

T10 & Miles & Student Representative &
Emphasizes student workload, employability, educational fairness, and gradual curriculum reform. \\

T10 & Tina & AI Education Researcher &
Emphasizes metacognition, critical AI use, ethical judgment, and integrating foundational skills with AI-supported learning. \\

\bottomrule
\end{tabularx}
\Description{This table lists the three agent personas assigned to each of the four deliberation tasks. For each persona, it gives the agent’s name, professional role, and core perspective on the task.}
\end{table*}

\subsection{Agent Stance Consistency.}
To validate agents' stance consistency across participation modes, we randomly sampled one session from each topic--mode combination, yielding 16 sessions and 48 persona--session trajectories. Researchers manually reviewed each agent's complete utterance trajectory against its assigned core stance, categorizing it as \textit{Consistent} (maintaining the assigned stance), \textit{Qualified} (acknowledging counterarguments or making concessions without abandoning the core stance), or \textit{Departed} (substantively contradicting or abandoning the assigned stance). No substantive departures were observed in any of the four participation modes.

\section{Task Selection Details} 
\label{app:task}

\subsection{Candidate Questions}

\begin{enumerate}[leftmargin=*]
    \item To what degree should universities allow students to use generative AI (e.g., ChatGPT) for completing course assignments if students properly disclose its use?

    \item AI is allowed to make preliminary medical diagnoses without a doctor's review in some areas with physician shortages. How should public health departments balance the risk of diagnostic errors from AI systems with the urgent need to address healthcare inequality?

    \item To what degree should global video streaming and entertainment platforms rely on data-driven viewer retention metrics versus artistic diversity when commissioning new creative content?

    \item To what degree should modern organizations trade off automated workplace monitoring data against subjective human evaluations when determining employee promotions?

    \item How should governments reconcile the tension between reducing urban carbon emissions and maintaining economic vitality and personal mobility when restricting private vehicles in city centers?

    \item How should tech companies navigate the tension between maximizing user privacy protections and collecting user data to train personalized algorithms for public safety and convenience?

    \item How should regulatory bodies navigate the trade-off between imposing preventive safety restrictions on emerging AI technologies and fostering competitive technological innovation?

    \item How should urban planners balance reclaiming public parking spaces for parks and community use against the infrastructure needs of residents who rely on private vehicles?

    \item How should local conservationists and tourism boards resolve the conflict between promoting mass experiential tourism for economic revitalization and limiting visitor footprints to prevent cultural degradation of heritage sites?

    \item To what degree should higher education institutions shift curriculum focus from technical execution skills (e.g., coding, translation) toward meta-cognitive abilities (e.g., critical prompt engineering, ethical judgment) in the era of advanced AI?
\end{enumerate}

\subsection{Screening Results}

\begin{table*}[tp]
\caption{Ratings of the Ten Candidate Open-Ended Tasks}
\label{tab:task_screening_results}
\centering
\small
\setlength{\tabcolsep}{4pt}
\renewcommand{\arraystretch}{1.15}
\begin{tabularx}{\linewidth}{@{}l >{\raggedright\arraybackslash}X cccccc@{}}
\toprule
\textbf{Task} &
\textbf{Topic} &
\shortstack{\textbf{Open-}\\\textbf{endedness}} &
\shortstack{\textbf{Refinement}\\\textbf{Potential}} &
\shortstack{\textbf{Expertise}\\\textbf{Requirement}} &
\shortstack{\textbf{Perspective}\\\textbf{Diversity}} &
\shortstack{\textbf{Task}\\\textbf{Complexity}} &
\shortstack{\textbf{Opinion}\\\textbf{Rigidity}} \\
\midrule
T1  & Generative AI in Coursework      & 5.80 $\pm$ 0.79 & 5.20 $\pm$ 1.03 & 2.70 $\pm$ 0.67 & 6.40 $\pm$ 0.70 & 6.40 $\pm$ 0.52 & 2.90 $\pm$ 0.74 \\
T2  & AI Medical Diagnosis             & 6.10 $\pm$ 0.74 & 6.00 $\pm$ 1.05 & 5.80 $\pm$ 0.92 & 6.40 $\pm$ 0.70 & 3.50 $\pm$ 1.35 & 2.50 $\pm$ 0.71 \\
T3  & Creative Content Commissioning   & 6.40 $\pm$ 0.97 & 5.30 $\pm$ 1.06 & 3.80 $\pm$ 1.40 & 6.40 $\pm$ 0.70 & 6.30 $\pm$ 0.48 & 3.30 $\pm$ 0.67 \\
T4  & Employee Promotion               & 6.00 $\pm$ 0.82 & 5.90 $\pm$ 0.74 & 3.30 $\pm$ 1.16 & 6.30 $\pm$ 0.82 & 5.90 $\pm$ 0.74 & 2.50 $\pm$ 0.71 \\
T5  & Urban Mobility                   & 6.50 $\pm$ 0.53 & 6.10 $\pm$ 0.74 & 3.90 $\pm$ 0.99 & 6.60 $\pm$ 0.52 & 5.70 $\pm$ 0.95 & 2.80 $\pm$ 0.63 \\
T6  & Data Governance                  & 6.30 $\pm$ 0.48 & 5.90 $\pm$ 0.57 & 4.10 $\pm$ 0.74 & 6.60 $\pm$ 0.52 & 5.70 $\pm$ 0.48 & 2.90 $\pm$ 0.74 \\
T7  & AI Safety Regulation             & 6.30 $\pm$ 0.67 & 6.10 $\pm$ 0.88 & 5.60 $\pm$ 0.52 & 6.80 $\pm$ 0.42 & 4.10 $\pm$ 0.88 & 2.40 $\pm$ 0.97 \\
T8  & Public Parking Reclamation       & 6.10 $\pm$ 0.57 & 5.60 $\pm$ 0.70 & 2.70 $\pm$ 0.67 & 6.70 $\pm$ 0.48 & 6.30 $\pm$ 0.82 & 3.20 $\pm$ 0.79 \\
T9  & Heritage Tourism                 & 6.40 $\pm$ 0.52 & 5.80 $\pm$ 0.79 & 4.30 $\pm$ 0.48 & 6.50 $\pm$ 0.71 & 5.50 $\pm$ 0.53 & 3.00 $\pm$ 0.67 \\
T10 & Curriculum Reform                & 6.30 $\pm$ 0.48 & 6.00 $\pm$ 0.67 & 4.00 $\pm$ 0.94 & 6.10 $\pm$ 0.88 & 5.70 $\pm$ 0.95 & 3.00 $\pm$ 1.05 \\
\bottomrule
\end{tabularx}
\Description{This table reports mean ratings and standard deviations for ten candidate tasks across six criteria. The criteria are open-endedness, refinement potential, expertise requirement, perspective diversity, task complexity, and opinion rigidity.}
\end{table*}

\section{Participant Demographics}
\label{app:demog}

\begin{table}[!htbp]
\caption{Participant Demographics}
\label{tab:participant_demographics}
\centering
\small
\setlength{\tabcolsep}{4pt}
\renewcommand{\arraystretch}{1.15}
\begin{tabularx}{\linewidth}{@{}l c c >{\raggedright\arraybackslash}X@{}}
\toprule
\textbf{Participant} & \textbf{Gender} & \textbf{Age} & \textbf{Discipline} \\
\midrule
P1  & Female & 25 & Automation \\
P2  & Female & 30 & Soil Science \\
P3  & Male   & 31 & Chemistry \\
P4  & Female & 23 & Agronomy \\
P5  & Male   & 28 & Materials Science and Engineering \\
P6  & Male   & 25 & Ophthalmology \\
P7  & Male   & 31 & Law \\
P8  & Male   & 25 & Harbor, Waterway and Coastal Engineering \\
P9  & Female & 34 & Biology \\
P10 & Female & 26 & Biology \\
P11 & Female & 28 & Biology \\
P12 & Female & 19 & Physics \\
P13 & Female & 24 & Education \\
P14 & Female & 23 & Basic Medicine \\
P15 & Male   & 28 & Polymer Science \\
P16 & Male   & 19 & Automation \\
P17 & Female & 28 & Pharmacy \\
P18 & Female & 20 & Environmental Science \\
P19 & Male   & 29 & Mechanical Engineering \\
P20 & Male   & 23 & Agricultural Remote Sensing \\
P21 & Female & 25 & Literature \\
P22 & Male   & 40 & Computer Science \\
P23 & Female & 39 & Museum Curatorship \\
P24 & Male   & 37 & Culinary Arts \\
P25 & Male   & 34 & Artificial Intelligence \\
P26 & Female & 34 & Communication Engineering \\
P27 & Male   & 29 & Game Design \\
P28 & Female & 20 & Human Resources \\
P29 & Male   & 31 & Microelectronics \\
P30 & Female & 27 & Human Resources \\
P31 & Male   & 35 & Control Engineering \\
P32 & Male   & 29 & Education \\
P33 & Female & 38 & Cybersecurity \\
P34 & Male   & 26 & Speech Therapy \\
P35 & Female & 33 & Chemistry \\
P36 & Male   & 23 & Computer Science \\
\bottomrule
\end{tabularx}
\Description{This table lists the anonymized ID, gender, age, and discipline of each of the 36 participants. Participants ranged from 19 to 40 years old and came from a variety of disciplines.}
\end{table}

\section{Discussion Duration and Turn Counts}
Table~\ref{tab:deliberation-exposure} summarizes discussion duration and turn counts across modes. Participants decided when to end each discussion (Sec.~5.2).

\begin{table}[!htbp]
\caption{Discussion duration and turn counts by mode. Duration and total turns are reported as mean $\pm$ SD. Agent turns are reported as means.}
\label{tab:deliberation-exposure}
\centering
\small
\setlength{\tabcolsep}{4pt}
\renewcommand{\arraystretch}{1.15}
\begin{tabular}{@{}l ccc@{}}
\toprule
Mode & Duration (min) & Total turns & Agent turns \\
\midrule
Observer    & $13.69 \pm 4.43$ & $9.22 \pm 3.78$  & 9.22  \\
Intervener  & $20.83 \pm 4.11$ & $16.03 \pm 5.38$ & 11.17 \\
Contributor & $23.20 \pm 4.78$ & $13.86 \pm 3.80$ & 10.65 \\
Director    & $18.90 \pm 5.14$ & $16.17 \pm 4.89$ & 14.00 \\
\bottomrule
\end{tabular}
\Description{This table compares discussion duration, total turns, and agent turns across the four modes. Contributor sessions lasted longest on average, and Director had the highest average numbers of total turns and agent turns.}
\end{table}

\section{Alternative Analyses of Within-Opinion Richness Change}
\label{app:match}

\paragraph{Pre- and post-deliberation statistics.}
Table~\ref{tab:match-descriptives} summarizes the initial and final opinions across 144 sessions, with 36 sessions per mode. We counted each Toulmin Argument Pattern (TAP) component type once per sub-opinion in which it appeared.

\begin{table}[!htbp]
\caption{Initial and final opinion statistics by mode. Word and sub-opinion counts are reported as mean (SD). TAP counts are totals across sub-opinions.}
\label{tab:match-descriptives}
\centering
\small
\setlength{\tabcolsep}{3pt}
\renewcommand{\arraystretch}{1.15}
\begin{tabular}{@{}lrrrrrr@{}}
\toprule
& \multicolumn{2}{c}{Word count}
& \multicolumn{2}{c}{Sub-opinion count}
& \multicolumn{2}{c}{TAP count} \\
\cmidrule(lr){2-3}\cmidrule(lr){4-5}\cmidrule(lr){6-7}
Mode & Initial & Final & Initial & Final & Initial & Final \\
\midrule
Observer    & 123.3 (48.3) & 176.6 (74.1) & 2.8 (1.2) & 4.1 (1.5) & 301 & 407 \\
Intervener  & 109.4 (46.3) & 181.6 (76.7) & 2.6 (1.2) & 4.4 (1.8) & 246 & 416 \\
Contributor & 108.4 (48.4) & 185.1 (96.2) & 2.4 (0.7) & 4.8 (1.8) & 250 & 435 \\
Director    & 110.8 (42.6) & 181.9 (74.3) & 2.6 (1.1) & 3.7 (1.6) & 242 & 414 \\
\bottomrule
\end{tabular}
\Description{This table compares initial and final opinions by mode using average word counts, average sub-opinion counts, and total Toulmin Argument Pattern component counts. All three measures increased after deliberation in each mode.}
\end{table}

\begingroup
\setlength{\emergencystretch}{2em}
\paragraph{Claim matching.}
GPT-5.5 (\texttt{gpt-5.5-2026-04-23}) proposed matches between initial and final sub-opinions based on their main claims. We allowed many-to-many matches to capture claims that participants split, merged, or restructured. Claims could remain unmatched. Two researchers independently checked the proposals against the full texts, refined group membership and boundaries, and resolved disagreements through discussion. They revised 42 of the 288 proposed groups and finalized 302 matched groups.
\par
\endgroup

\paragraph{Elaboration scoring.}
The same researchers independently rated the initial and final versions of each matched group using a five-point rubric refined through 10 pilot cases. The rubric assessed how fully participants developed each claim through reasons, evidence, qualifications, or counterconsiderations. The researchers were blinded to mode labels and original TAP richness scores throughout matching and rating. Their ratings yielded a linearly weighted Cohen's $\kappa=.72$, and they resolved disagreements through discussion.

GPT-5.5 also applied the original TAP rubric (Sec.~5.4.1), counting each component type at most once per side of a matched group. Mode-blinded human validation of both sides of 44 groups (11 per mode) yielded a macro-F1 of approximately $.84$ across the six TAP components.

\paragraph{Session-level analysis.}
We excluded two sessions with complete stance reversals and one with no valid matched group, leaving 141 sessions. For each session, we averaged the final-minus-initial differences across its matched groups, separately for human ratings and TAP counts. Let $\mathcal{M}$ denote the set of matched groups in a session and $(a,b)$ denote the initial and final claim content in each group. We computed
\[
\Delta R_w^{S}
  = \frac{1}{|\mathcal{M}|}
    \sum_{(a,b)\in\mathcal{M}} \bigl[S(b)-S(a)\bigr],
  \qquad S\in\{H,T\},
\]
where $H$ is the consensus human rating and $T$ is the TAP component count. Table~\ref{tab:match-results} reports the mean changes by mode alongside the original measure recomputed on the same sessions.

\begin{table}[!htbp]
\caption{Matched-claim coverage and mean within-opinion richness changes by mode. Both matched measures and the original measure use the same 141 sessions.}
\label{tab:match-results}
\centering
\small
\setlength{\tabcolsep}{3pt}
\renewcommand{\arraystretch}{1.15}
\begin{tabular}{@{}l r r r r r@{}}
\toprule
Mode & Sessions & \shortstack[r]{Matched\\groups} & $\Delta R_w^{H}$ & $\Delta R_w^{T}$ & \shortstack[r]{Original\\$\Delta R_w$} \\
\midrule
Observer    & 35 & 80 & $+0.02$ & $+0.05$ & $-0.43$ \\
Intervener  & 36 & 76 & $+0.42$ & $+0.35$ & $+0.08$ \\
Contributor & 35 & 64 & $+0.20$ & $+0.13$ & $-0.19$ \\
Director    & 35 & 82 & $+0.43$ & $+0.39$ & $+0.39$ \\
\bottomrule
\end{tabular}
\Description{This table reports the number of sessions and matched claim groups in each mode, along with average changes in claim elaboration. It compares human ratings and Toulmin Argument Pattern component counts for matched claims with the original within-opinion richness measure, using the same 141 sessions.}
\end{table}

\section{Robustness Checks for Topic and Session Order}
\label{app:robustness}

To examine whether mode differences remained robust after
accounting for topic and session order, we fitted linear
mixed-effects models for five session-level outcomes. 
Each model included participation mode and the
topic--session-order block as fixed effects and
participant as a random intercept. Models were estimated
using restricted maximum likelihood (REML), with
fixed effects assessed using Satterthwaite $F$-tests.

\begin{table}[!htbp]
\caption{Mixed-effects model results accounting for
topic and session order. All tests have degrees of
freedom $(3,102)$. Reported $p$-values are unadjusted.}
\label{tab:robustness}
\centering
\small
\setlength{\tabcolsep}{3pt}
\renewcommand{\arraystretch}{1.15}
\begin{tabularx}{\linewidth}{@{}>{\raggedright\arraybackslash}X rrrr@{}}
\toprule
& \multicolumn{2}{c}{Mode}
& \multicolumn{2}{c}{Topic--Order Block} \\
\cmidrule(lr){2-3}\cmidrule(lr){4-5}
Outcome & $F$ & $p$ & $F$ & $p$ \\
\midrule
Within-Opinion Richness  & 6.28 & $<.001$ & 0.63 & .595 \\
Between-Opinion Richness & 4.98 & .003   & 0.83 & .483 \\
Quality Change           & 5.28 & .002   & 2.27 & .085 \\
Cognitive Load           & 3.60 & .016   & 1.27 & .290 \\
Subjective Certainty Change
& 6.30 & $<.001$ & 0.14 & .936 \\
\bottomrule
\end{tabularx}
\Description{This table presents linear mixed-effects model results for five outcomes. For each outcome, it reports F statistics and unadjusted p-values for participation mode and the combined topic and session order block.}
\end{table}

As shown in Table~\ref{tab:robustness}, the overall mode
effects remained significant at the nominal .05 level
across all five outcomes, consistent with the primary
nonparametric analyses. No significant block effects
were detected. All models
converged, with residual diagnostics suggesting
unequal variances across modes for three outcomes.
We therefore retain the nonparametric tests as our
primary analyses and interpret these models as
supplementary robustness checks.

\section{Supplementary Interaction Analysis}
\label{app:interaction}

To examine whether the procedural and epistemic
contrasts varied with their respective configurations,
we computed a participant-level interaction contrast
as $(D-I)-(C-O)$, where $O$, $I$, $C$, and $D$ denote
Observer, Intervener, Contributor, and Director,
respectively. We tested these contrasts against zero
using two-sided Wilcoxon signed-rank tests and report
their means as unstandardized effect sizes with
95\% confidence intervals (CIs). Holm correction was
applied across the four supplementary interaction tests.

\begin{table}[!htbp]
\caption{Supplementary interaction contrasts across
the four participation modes. CIs are unadjusted.}
\label{tab:interaction}
\centering
\small
\setlength{\tabcolsep}{3pt}
\renewcommand{\arraystretch}{1.15}
\begin{tabularx}{\linewidth}{@{}>{\raggedright\arraybackslash}X l l r r@{}}
\toprule
Outcome & Estimate & 95\% CI & $p$ & Holm $p$ \\
\midrule
Within-Opinion Richness
& .07 & [-.68, .81] & .808 & .808 \\
Between-Opinion Richness
& -1.81 & [-2.95, -.53] & .0125 & .050 \\
Opinion Quality
& -.35 & [-1.04, .35] & .154 & .462 \\
Subjective Certainty
& .28 & [-.15, .72] & .210 & .462 \\
\bottomrule
\end{tabularx}
\Description{This table reports interaction estimates for procedural and epistemic influence across four outcomes. Each row gives the estimated contrast, its unadjusted 95 percent confidence interval, and both raw and Holm-adjusted p-values. The contrast for between-opinion richness had the largest magnitude.}
\end{table}

Between-opinion richness showed the clearest interaction
pattern, consistent with the contrasting breadth gains
observed in Contributor and Director. The remaining
outcomes showed no statistically significant interaction.
These contrasts characterize the four implemented
configurations rather than isolated causal effects of
the influence dimensions.